\documentclass{aa}  

\usepackage{graphicx}
\usepackage{txfonts}
\usepackage{lipsum}
\usepackage{subcaption}         
\usepackage{lscape}             
\usepackage{placeins}           

\usepackage{txfonts,textcomp}
\usepackage{xcolor}
\usepackage{overpic}                               
                                
\usepackage{hyperref}
\begin{document}
   \title{Photospheric vortex flows and recurrent coronal heating in a Parker-type braided loop}

   \author{N.~Vasantharaju\inst{1}\corrauth{naganna@mps.mpg.de}        
        \and H.~Peter\inst{1,2}\email{peter@mps.mpg.de}
        \and L. P.~Chitta\inst{1}\email{chitta@mps.mpg.de}
        \and D. I.~Pontin\inst{3}\email{David.Pontin@newcastle.edu.au}
        \and S.~Mandal\inst{4}\email{sudip.mandal@manipal.edu}
        }

   \institute{%
    Max Planck Institute for Solar System Research, 
    Justus-von-Liebig-Weg 3, 37077 Göttingen, Germany
    \and
    Institut f\"ur Sonnenphysik (KIS), Georges-K\"ohler-Allee 401A, 79110 Freiburg, Germany
    \and
    University of Newcastle, University Dr, Callaghan, NSW 2308, Australia
    \and
    Manipal Centre for Natural Sciences, Manipal Academy of Higher Education, Manipal, Karnataka 576104, India
    }

   \date{Received 2 September 2026 /  Accepted 7 December 2026}

\abstract{
We report observations of a coronal loop exhibiting signatures consistent with magnetic braiding as proposed by Eugene Parker. The loop exhibits apparent unwinding of braided strands accompanied by elongated loop-aligned brightenings, without evidence for a strong collimated plasma outflow. Coordinated IRIS SJI~1400~\AA\ and Solar Orbiter EUI/HRI$_{\rm EUV}$~174~\AA\ observations reveal a multithermal fine structure in which cooler transition-region emission ($\sim$0.05--0.08~MK) forms a broader envelope surrounding narrower, hotter coronal strands ($\sim$0.8--2~MK). The structure is rooted in a unipolar positive-polarity magnetic-network region located along a supergranular convergence lane, providing a favorable environment for the recurrent generation of photospheric vortical motions. Our analysis of photospheric flows shows enhancements in the horizontal velocity, the unsigned vertical vorticity, and in a proxy for the vertical Poynting flux, all starting approximately 2 to 4~min prior to recurrent coronal brightenings. We quantify the associated photospheric twist from the measured vorticity, finding a modest injected twist whose free magnetic energy nonetheless contributes a non-negligible fraction of the independently estimated coronal thermal energy, favoring relatively prompt, footpoint-driven energy transport over prolonged storage of magnetic stress. These results suggest that torsional Alfv\'{e}nic disturbances inject twist and magnetic stress into the braided coronal structure. Taken together, the observations support a scenario in which recurrent photospheric rotational motions drive the formation of the braided loop, followed by reconnection-driven relaxation manifested as strand unwinding and recurrent coronal brightenings.
}


   \maketitle
   \nolinenumbers

\section{Introduction}
\label{intro}

More than five decades ago, \citet{Parker1972} proposed that the solar corona is heated through the continuous braiding of magnetic field lines by random photospheric footpoint motions. In Parker's hypothesised mechanism, strands of neighboring magnetic flux lines within a coronal loop are twisted and tangled with one another, thin current sheets form at the interfaces between misaligned field lines. These current sheets become unstable and subsequently undergo rapid magnetic reconnection, releasing the accumulated magnetic energy as a sequence of impulsive heating events called nanoflares \citep{Parker1983, Parker1988}. When such events occur frequently across the many elemental strands within a coronal loop, their cumulative effect can, in principle, sustain the observed million-degree coronal temperatures \citep{Klimchuk2015}.

Past numerical simulations \citep{Hendrix1996, Galsgaard1996} confirmed that Parker's braiding model provides sufficient energy to heat the corona, establishing it as a viable coronal heating mechanism \citep[see][for a review]{2020LRSP...17....5P}. The flux-tube tectonics model subsequently extended Parker's braiding framework to explain quiet-Sun coronal heating, in which small-scale, ephemeral photospheric flux elements fragment and migrate toward the boundaries of supergranular cells, leading to the formation of current sheets along the separatrix surfaces that form at the interfaces between field lines rooted in different flux elements \citep{Priest2002}. More recently, three-dimensional MHD simulations combining flux-tube tectonics with footpoint braiding \citep{Cosima2026} have provided a more comprehensive picture of coronal heating. Another class of models treats Parker's braiding scenario as a MHD turbulence problem, in which energy injected at large spatial scales by footpoint motions cascades to small dissipative scales where it is converted into heat \citep{Rappazzo2008, Rappazzo2010}. Regardless of the specific theoretical interpretation, both approaches identify magnetic stressing by photospheric motions as a fundamental driver of coronal heating.

Despite its theoretical appeal, direct observational confirmation of magnetic braiding was not achieved until more than four decades after Parker's original proposal, primarily owing to the limited spatial resolution ($<$1\arcsec) of earlier solar telescopes. 
\citet{Cirtain2013} reported an observation that they interpreted as the first direct detection of magnetic reconnection between braided coronal strands using the High-resolution Coronal Imager (Hi-C), which achieved a spatial resolution of $\leq$250~km. However, as subsequently discussed by \citet{Peter2022}, the braiding structure in \citet{Cirtain2013} is more consistent with a flux-rope-like topology involving multiple footpoints and systematic shearing motions accompanied by flux cancellation \citep{Thalmann2014, Tiwari2014}, rather than the convective footpoint braiding envisaged by \citet{Parker1988}. More recently, \citet{Chitta2022}, using comparable spatial resolution achieved with the Extreme Ultraviolet Imager aboard Solar Orbiter, detected braiding in only a small number of loop systems, concluding that apparent braiding is relatively uncommon in the corona. Moreover, existing detections of braided structures have remained largely confined to loops overlying chromospheric filament channels or associated with flux-rope-like topologies. As noted by \citet{Pontin2017}, several factors conspire to hinder the direct identification of magnetic braiding, including line-of-sight projection effects, limited instrumental resolution, and the transient nature of the associated energy release. Moreover, even in the absence of these observational limitations, a genuinely braided magnetic field need not produce visually braided emission, since the observed emissivity reflects the local plasma temperature and density distribution rather than the underlying field-line geometry directly which makes braiding one of the most theoretically compelling yet observationally under-constrained mechanisms proposed for coronal heating \citep{Parnell2012}.

As the solar atmosphere is highly coupled, observational tests of the Parker braiding scenario require connecting the photospheric driver to the subsequent coronal response. However, two key aspects of the braiding scenario remain poorly constrained by existing observations. First, although photospheric vortical motions are known to inject twist and magnetic helicity into the overlying atmosphere through torsional Alfv\'{e}nic disturbances \citep{Wedemeyer2012, Liu2019, Tziotziou2020}, a direct, time-resolved observational link between such photospheric driving and the subsequent onset of coronal brightening associated with the relaxation of braided magnetic fields has yet to be firmly established. Second, numerical models predict that the degree of field-line twist, and hence the distribution of magnetic stress and heating, varies systematically across the cross-section of braided loop bundles \citep{Pontin2017, Pontin2026}. However, simultaneous, co-spatial observations spanning transition-region and coronal temperatures that can test this prediction within a single loop system remain rare.

To address these observational gaps, we present comprehensive, coordinated multi-instrument observations of a coronal loop exhibiting signatures consistent with Parker-type magnetic braiding. Using co-aligned observations from the Extreme Ultraviolet Imager aboard Solar Orbiter, the Interface Region Imaging Spectrograph, and the Atmospheric Imaging Assembly and Helioseismic and Magnetic Imager aboard the Solar Dynamics Observatory, we characterize the multi-thermal fine structure of the loop system, establish the temporal relationship between photospheric vortical motions and subsequent coronal brightenings, and assess whether the estimated photospheric energy injection is sufficient to account for the observed coronal heating. Section~\ref{obs} describes the observations and data co-alignment. Section~\ref{res} presents the analysis and characterization of the loop structure and its footpoint region. Section~\ref{dis} discusses the results within the Parker braiding framework, and Sect.~\ref{conc} summarizes our conclusions.

\section{Observations}
\label{obs}

We investigate a structure in the peripheral region of NOAA Active Region (AR) 12960 on 2022 March 7, using near-simultaneous observations from Solar Orbiter \citep{2020A&A...642A...1M}, the Interface Region Imaging Spectrograph (IRIS;~\citealp{DePontieu2014}), and the Solar Dynamics Observatory (SDO;~ \citealp{2012SoPh..275....3P}). While the feature is seen at low transition region temperatures (with IRIS) and at supposedly coronal temperatures (with Solar Orbiter and SDO), we still refer to this feature as a ``coronal structure'' in the following. This is because it certainly reaches up to coronal heights some 15 to 20\,Mm along a coronal loop.

The High Resolution Imager in the EUV channel (HRI$_{\rm{EUV}}$) of the Extreme Ultraviolet Imager (EUI; \citealp{Rochus2020}) onboard Solar Orbiter observes solar plasma at temperatures primarily around 1~MK through the 174~\AA\ passband, dominated by \ion{Fe} {IX} \& \ion{Fe} {X} emission lines. The instrument has  an image scale of 0\farcs492 per pixel. We used calibrated Level-2 HRI$_{\rm{EUV}}$ data\footnote{\url{https://www.sidc.be/EUI/data/releases/202301_release_6.0}} spanning 01:30--03:00~UT. The cadence is non-uniform: 5~s from 01:35:56~UT to 02:14:02~UT, and 12~s from 02:14:22~UT to 03:00:00~UT. On 2022 March 7, Solar Orbiter was located at a heliocentric distance of $\sim$0.5~AU, corresponding to a spatial sampling of approximately 178~km per pixel. The spacecraft was nearly aligned with the Sun--Earth line, with a separation angle of $\sim$$-$0.5$^{\circ}$, enabling a direct comparison with Earth-orbiting observatories such as IRIS and SDO (Fig.~\ref{Fig1}(j)).

IRIS is a slit-based imaging spectrograph. However, as the spectrograph slit did not cover the feature studied here, we used only the Slit-Jaw Images (SJI) obtained in the 1400~\AA\ passband. Away from pure quiet Sun features, the SJI 1400~\AA\ channel is dominated by \ion{Si}{IV} 1393.8/1402.8~\AA\ emission formed in ionization equilibrium at transition-region temperatures of $\sim$0.06--0.08~MK. The SJI dataset has a field of view (FOV) of $167\arcsec \times 175\arcsec$ and a cadence of 6~s. The Level-2 SJI data are spatially binned to 0\farcs3327 per pixel to improve the signal-to-noise ratio, corresponding to a spatial scale of $\sim$240~km per binned pixel on the Sun.

The feature is also observed in multiple wavelength channels of the Atmospheric Imaging Assembly (AIA; \citealp{2012SoPh..275...17L}) onboard SDO. AIA provides full-disk EUV images in seven wavelength bands with a cadence of 12~s and a spatial sampling of 0\farcs6 per pixel. The feature is detected in five EUV passbands centered at 304~\AA, 171~\AA, 131~\AA, 193~\AA, and 211~\AA, each sensitive to plasma at different characteristic temperatures. The 304~\AA\ channel is primarily dominated by \ion{He}{II} emission formed at transition-region temperatures of $\sim$0.05~MK, with a weaker coronal contribution near $\sim$1.5~MK \citep{Odwyer2010,Boerner2012}. The 171~\AA\ channel is dominated by \ion{Fe}{IX} emission formed at $\sim$0.7~MK. The 131~\AA\ channel has a bimodal temperature response, with contributions from \ion{Fe}{VIII} formed at $\sim$0.4~MK and \ion{Fe}{XXI} at $\sim$11~MK. The 193~\AA\ channel is primarily dominated by \ion{Fe}{XII} emission formed at $\sim$1.5~MK, with an additional high-temperature contribution near $\sim$20~MK under flaring conditions. The 211~\AA\ channel is dominated by \ion{Fe}{XIV} emission formed at $\sim$2~MK. The feature is not detected in the AIA 335~\AA\ and 94~\AA\ channels (see Appendix~\ref{app1}). For the AR plasma, the 335~\AA\ channel is primarily sensitive to \ion{Fe}{XVI} emission formed at $\sim$2.5--3~MK, while the 94~\AA\ channel is dominated by \ion{Fe}{XVIII} emission formed at $\sim$7~MK \citep{Odwyer2010}. The absence of emission in these channels indicates that the plasma temperature of the event likely remained below $\sim$2.5~MK.

The corresponding photospheric magnetic field observations are obtained from the Helioseismic and Magnetic Imager (HMI; \citealp{2012SoPh..275..207S}) onboard SDO. Line-of-sight magnetic field ($B_{\rm{LOS}}$) measurements with a cadence of 45~s are used to study the magnetic configuration and horizontal velocity field in the footpoint region.

To coalign the IRIS SJI 1400~\AA, HRI$_{\rm{EUV}}$, AIA, and HMI $B_{\rm{LOS}}$ magnetogram datasets, we extracted the World Coordinate System (WCS; \citealt{Greisen2002}, \citealt{Thompson2006}) information from the FITS headers of each dataset and adopted the IRIS SJI 1400~\AA\ image as the reference frame. Using the WCS routines available in SolarSoftWare (SSW), Stonyhurst heliographic coordinates were computed for the IRIS reference image and mapped to the observing times of the other datasets by accounting for solar differential rotation. The transformed coordinates were subsequently converted to the corresponding pixel positions in each dataset, and the images were interpolated onto the IRIS SJI 1400~\AA\ grid to produce the final coaligned observations. For HRI$_{\rm EUV}$, the initial coalignment was based on the WCS information in the HRI$_{\rm EUV}$ FITS headers, which provides an approximate pointing reference but does not fully account for residual pointing variations \citep{Berghmans2023}. We subsequently refined the coalignment using feature-based cross-correlation with AIA and IRIS observations, achieving an estimated alignment uncertainty of approximately $\pm 2$ HRI$_{\rm EUV}$ pixels.

The co-aligned observations were used to study the coronal feature, which exhibits loop-aligned brightenings at three distinct time intervals without any detectable collimated plasma outflow (see Appendix~\ref{app2}). The three recurrent brightenings, labeled S1, S2, and S3, are shown near their respective peak times in Figs.~\ref{Fig1}(d--f) for IRIS SJI~1400~\AA\ and in Figs.~\ref{Fig1}(g--i) for HRI$_{\rm EUV}$. The footpoint region is dominated by positive-polarity magnetic fields, with no negative-polarity field detected at the HMI resolution limit, as indicated by the overlaid HMI $B_{\rm LOS}$ contours. The co-aligned observations further reveal a multi-stranded structure with notable morphological differences between the HRI$_{\rm EUV}$ and IRIS SJI~1400~\AA\ images, particularly for S1, which motivated the detailed analysis presented in Sect.~\ref{res}.

\section{Results and analysis}
\label{res}
In the following, we present the analysis of S1, which exhibits a multistranded structure with clear braiding signatures and shows morphological differences when observed in different (temperature) passbands. In contrast, S2 and S3 do not show similarly clear braided structures at the spatial resolution of about 360 km, nor do they exhibit significant morphological differences among the passbands. S2 nevertheless shows indications of unwinding associated with localized brightenings (see Appendix~E), although these signatures are less pronounced than those observed in S1. We therefore focus on the morphological differences and unwinding signatures of S1 in Sects.~\ref{res1} and~\ref{res2}, respectively. The investigation of horizontal motions of field-line footpoints of the loop system during S1, S2, and S3 is presented in Sect.~\ref{res3}.

\subsection{Loop structure}
\label{res1}

To investigate the apparent structural differences of S1 between co-aligned observations in the transition-region and coronal-temperature passbands, we compute cross-sectional intensity profiles, normalized to the average intensity along each slit ($I/I_{\rm avg}$), along slits placed at four positions across the feature in near-simultaneous IRIS SJI~1400~\AA\ and HRI$_{\rm EUV}$ images (Fig.~\ref{Fig2}a--d). The IRIS SJI~1400~\AA\ contours overlaid on the HRI$_{\rm EUV}$ image in Fig.~\ref{Fig2}(d) show that the S1 structure observed in HRI$_{\rm EUV}$ is spatially confined within the broader extent of S1 observed in IRIS SJI~1400~\AA. The corresponding $I/I_{\rm avg}$ profiles along the four slits are shown in Figs.~\ref{Fig2}(e)--(h). The mean error bars shown in Fig.~\ref{Fig2}(e) represent the mean uncertainties in the normalized intensities for HRI$_{\rm EUV}$ and IRIS SJI~1400~\AA, computed along the corresponding slit lengths following the noise-estimation procedure described in Appendix~\ref{app3}.

The IRIS SJI 1400~\AA\ cross-sectional intensity profiles show double-peaked structures at all four slit positions, as shown in Fig.~\ref{Fig2}(e)--(h). Although the double-peaked profile near the footpoint, corresponding to the red dashed slit, is marginal within the estimated uncertainty, the IRIS SJI 1400~\AA\ profiles show that S1 exhibits a double-stranded structure along most of its length. In contrast, the HRI$_{\rm EUV}$ cross-sectional intensity profiles show a single-peaked structure near the footpoint and double-peaked structures at higher positions along the feature. Except for the slit position shown in Fig.~\ref{Fig2}(h), the peak locations in IRIS SJI 1400~\AA\ and HRI$_{\rm EUV}$ are not co-spatial at the remaining slit positions. The separation between the double peaks also varies along the length of S1 in both passbands, showing non-uniform structuring across the feature.

The cross-sectional intensity profiles further show that the S1 structure observed in IRIS SJI 1400~\AA\ is systematically broader than that observed in HRI$_{\rm EUV}$ at all slit positions. Together with the spatial confinement of the HRI$_{\rm EUV}$ emission within the IRIS SJI 1400~\AA\ contour, these measurements show that S1 exhibits a spatially non-uniform, passband-dependent morphology, with broader emission in IRIS SJI 1400~\AA\ and narrower emission in HRI$_{\rm EUV}$. The observed differences in width, peak location, and peak separation show that the fine-scale structure of S1 is different in the IRIS SJI 1400~\AA\ and HRI$_{\rm EUV}$ passbands, and that this structure has morphological variations from the footpoint toward higher positions along the feature. These multi-thermal structural differences provide the observational basis for examining the possible braiding and unbraiding signatures in S1 in Sect.~\ref{res2}.

\subsection{Unwinding signatures}
\label{res2}
We observe the unwinding of strands in the S1 feature at the onset time ($\approx$ 01:58:42 UT) of the intensity enhancement seen in the HRI$_{\rm EUV}$ light curves (see Appendix~\ref{app4}). This temporal coincidence, together with the spatial localization of the initial brightenings in the regions of the coronal loop where the subsequent strand unwinding is observed, is consistent with reconnection-driven relaxation of the braided strands of S1 (see Appendix~\ref{app5}). The unwinding episode of the braided S1 structure in the HRI$_{\rm EUV}$ waveband is illustrated in Fig.~\ref{Fig3} (and accompanying movie). To quantify the unwinding dynamics, two slits (dashed lines) were placed across the braided S1 structure at the locations of apparent braided knots, as shown in Fig.~\ref{Fig3}(a). In the subsequent temporal snapshots Fig.~\ref{Fig3}(b–d), the slit locations are indicated by white arrows. The corresponding cross-sectional intensity profiles extracted along these slits are presented in Fig.~\ref{Fig3}(e–h).

The unwinding of the strands, particularly at the locations indicated by the arrows, is clearly visible. The initially braided strands seen in Fig.~\ref{Fig3}(a,b) evolve into more separated and relaxed strands in Fig.~\ref{Fig3}(c,d). Correspondingly, the cross-sectional intensity profiles transition from single-peaked to double-peaked profiles, consistent with the spatial separation of strands during the unwinding process. We verified the enhancement of loop width during this transition by fitting single Gaussian function to each profile during this transition (Appendix~\ref{app:width}), following the methodology of \citet{Vasanth2025}. The overall FWHM fluctuates by about 1 pixel from frame to frame and is therefore not a reliable standalone diagnostic, but a resolved double peak appears only during 01:58:42--01:58:47~UT. Importantly, the dip between the two peaks in the double-peaked profiles is significant and lies well above the mean error level, indicating that the observed separation is not an artifact of noise fluctuations. Furthermore, the separation between the two peaks exceeds $\sim$500~km, which is larger than the effective spatial resolution of HRI$_{\rm EUV}$. This confirms that the strand separation is well resolved, thereby providing strong observational evidence for the unwinding of the braided structure in S1. The width of each individual resolved peak, about 3 pixels (530~km), supports the characteristic strand radius of 250~km adopted in Sect.~4.4 and Appendix~\ref{app:twist}. We cannot exclude sequential brightening of stationary substructures as an alternative explanation for this transition, based solely on the image sequence in a single waveband. However, we believe the transition as genuine unwinding of the braided strands, favored by the coincidence of this narrow double peak window (01:58:42--01:58:47~UT) with the onset of reconnection, the spatial localization of the brightenings, the preceding enhancement in twist injection rate, and the estimated arrival of the photospheric twist disturbance at coronal heights (Sect.~\ref{dis3}). The footpoint region of this braided structure is explored in the following section.

\subsection{Photospheric motions}
\label{res3}
In this section, we analyze the photospheric footpoint motions of the coronal feature associated with three recurrent brightenings.

\subsubsection{Random motions in the footpoint region}
\label{res3a}

The footpoint region of the coronal feature is dominated by positive-polarity magnetic flux. As shown in Fig.~\ref{Fig4}(a) and (b), the blue contours represent the $+$20~G $B_{\rm{LOS}}$ level, broadly delineating the footpoint region, whereas the red contours mark the $-$20~G $B_{\rm{LOS}}$ patches that are quite small and located relatively far from it. The strong positive-polarity flux concentrations, outlined by the green contours corresponding to $B_{\rm{LOS}} \geq +$100~G within the blue-contour region, exhibit apparently random motions. These motions lead to repeated merging and fragmentation of the strong flux elements throughout the entire interval during which the coronal brightening episodes S1, S2, and S3 were observed.

To quantify these motions, we apply the Differential Affine Velocity Estimator \citep[DAVE;][]{Schuck2006,Schuck2008} to a time series of HMI $B_{\rm{LOS}}$ magnetograms with a cadence of 45~s. The analysis covers a region of interest (ROI) of $60 \times 60$ pixels, marked by the white dashed rectangle in Fig.~\ref{Fig4}(a) and (b). We determine the optimal DAVE apodization window size through a convergence test, considering window sizes of 16, 18, 19, 20, 22, and 24 pixels within the ROI. For window sizes of $\geq$20 pixels, the mean horizontal velocity, $V_{\rm{h}} = ({V_x^2 + V_y^2})^{1/2}$, stabilizes at approximately 0.6 to 0.7~km~s$^{-1}$, whereas smaller window sizes yield systematically larger values, indicating an increased contribution from noise. Based on this convergence analysis, we adopt a window size of 19 pixels as the optimal value. (Here the $x-$ and $y-$indices refer to the solar-$x$ and solar-$y$ coordinates.)

We compute the horizontal velocity field over the full ROI, but the velocity vectors in Fig.~\ref{Fig4}(c--f) are displayed only over the strong-field regions defined by $|B_{\mathrm{LOS}}| \geq 100$~G, as indicated by the green contours. The displayed vectors are temporally averaged over 20-minute intervals to suppress noisy directional fluctuations and to emphasize the overall motion pattern of the strong flux elements. The mean values of $V_{\rm{h}}$ reported in Fig.~\ref{Fig4}(c--f) are calculated from the velocity magnitudes within the green-contour regions, thereby reducing the influence of weak-field noise on the quantitative speed estimates. The orange ellipse in Fig.~\ref{Fig4}(c--f) marks the area closely enclosing the apparent footpoints of the loop (hereafter referred to as the footpoint region). Within this region, the strong flux concentrations undergo repeated episodes of merging and separation, indicative of significant random footpoint motions, whereas regions outside the oval show no comparable level of dynamical activity. This spatial distinction is evident in Fig.~\ref{Fig4}(c--f), where HMI $B_{\mathrm{LOS}}$ maps are shown at representative times during S1, S2, and S3, capturing epochs when strong magnetic flux concentrations are actively undergoing merging and separation. During this entire observational period, no significant emergence of positive-polarity magnetic flux is detected within the footpoint region (see Appendix~\ref{app5}). These observations show that the footpoint region is characterized by persistent random motions of pre-existing strong positive-polarity flux elements during the recurrent coronal brightening episodes.

\subsubsection{Rotational motions prior to S1}
\label{res3b}

We detect rotational motions in the footpoint region of the loop prior to S1. The instantaneous $V_{\rm h}$ maps overlaid on the corresponding HMI $B_{\mathrm{LOS}}$ magnetograms are displayed in Fig.~\ref{Fig5}(a and b). The rotational motions observed in the strong flux elements marked by green contours are of spatial scale less than 10 pixels ($<$3.6~Mm) in both the $x$- and $y$-directions. Unlike the 20-minute temporal averaging in Sect.~\ref{res3a}, which suppresses short-timescale directional fluctuations and highlights the general pattern of horizontal motions of the strong flux elements, a shorter averaging interval is required here to examine transient rotational motions occurring on photospheric granulation timescales, which have a mean lifetime of about 6~min \citep{Hirzberger1999}. The $V_{\rm h}$ vectors within the orange oval reveal a rotational (swirling) flow pattern. This rotational pattern remains visible after averaging the $V_{\rm h}$ maps over 6~min, as shown in Fig.~\ref{Fig5}(c). The persistence of the rotational pattern after 6-minute temporal averaging indicates that the detected rotational motion is not an artefact of frame-to-frame directional fluctuations in the velocity field, but is a coherent flow structure present over a timescale comparable to the lifetime of photospheric granulation in the footpoint region. Importantly, these photospheric rotational motions occur at the apparent footpoint region of the loop system prior to the unwinding signatures observed in HRI$_{\rm EUV}$ (Sect.~\ref{res2}), and have strong implications for the energy transport to the upper atmosphere (Sect.~\ref{dis2}).

\subsubsection{Footpoint region in the supergranular network}
\label{res3c}

To investigate the large-scale flow environment of the footpoint region, we compute the horizontal divergence, $\nabla \cdot \mathbf{V}_{\rm h}$, using the horizontal velocity fields derived from \texttt{DAVE}. Prior to computing the divergence, the horizontal velocity fields are spatially smoothed with a Gaussian kernel with a full width at half maximum (FWHM) of 4~Mm, corresponding to approximately 11~HMI pixels, in order to suppress granular- and mesogranular-scale fluctuations and to emphasize the supergranular flow pattern. The resulting four-hour time-averaged divergence map over the interval 00:30\,--\,04:30~UT is shown in Fig.~\ref{Fig6}(b). The corresponding four-hour time-averaged horizontal velocity vectors, overlaid on the divergence map, are shown in Fig.~\ref{Fig6}(c).

The footpoint region, marked by the orange oval in Figs.~\ref{Fig4} and~\ref{Fig5}, is located within a supergranular convergence lane, which appears as a dark region in the divergence map shown in Fig.~\ref{Fig6}(b). Supergranular convergence lanes are spatially associated with magnetic network regions, as indicated by the co-spatial magnetic flux concentrations in the HMI $B_{\mathrm{LOS}}$ map and the enhanced transition-region network emission in the IRIS SJI 1400~\AA\ image, shown in Fig.~\ref{Fig6}(d) and (e), respectively. The zoomed-in view of the four-hour time-averaged horizontal velocity field reveals large-scale flows converging toward the supergranular boundary in which the footpoint region is embedded (Fig.~\ref{Fig6}(f)).

Taken together, these results demonstrate that the footpoint region of the coronal feature is embedded in a magnetic network region located along a supergranular convergence lane. The possible implications of the footpoint region's location within a supergranular convergence lane for the observed recurrent coronal brightenings will be discussed in Sect.~\ref{dis2}.

\subsection{Photospheric flow and energy-flux proxy enhancements prior to coronal brightenings}
\label{res4}

We examine the temporal evolution of photospheric flow-related quantities in relation to the recurrent coronal brightenings S1, S2, and S3. The normalized HRI$_{\rm EUV}$ intensity light curve, obtained from a $3 \times 3$ pixel subregion near the footpoint of the brightenings, is shown as the green curve in Fig.~\ref{Fig7}(a), and the peak times of S1, S2, and S3 are marked by the black vertical dot-dashed lines. All time series shown in Fig.~\ref{Fig7} cover the time interval 01:34--03:00~UT, which includes all three brightenings. We compute the photospheric flow-related quantities within the same field of view used for the DAVE analysis, indicated by the white dashed square in Fig.~\ref{Fig4}. This footpoint region lies along a supergranular boundary (Sect.~\ref{res3c}), where the photospheric magnetic field is typically concentrated. Observations indicate that the internetwork magnetic field has strengths of approximately $10$--$100$~G \citep{Stenflo1982}, whereas the network field is characterized by spatially averaged strengths of $\geq$100~G \citep{Bommier2007,Bommier2009}. We therefore use only the pixels satisfying $|B_{\rm LOS}| \geq 100$~G to identify the network magnetic concentrations in the footpoint region at each time step, corresponding to the green-contour regions shown in Figs.~\ref{Fig4} and~\ref{Fig5}. The temporal evolution of the mean magnetic-field strength, $\langle B_{\rm LOS} \rangle$, computed over these strong-field pixels, is shown in Fig.~\ref{Fig7}(b). The spatially averaged horizontal speed, $\langle V_{\rm h} \rangle$, is shown in Fig.~\ref{Fig7}(c). We also compute the vertical vorticity from the DAVE velocity field as $\omega_z = \partial V_y/\partial x - \partial V_x/\partial y$ and plot the spatially averaged unsigned vertical vorticity, $\langle |\omega_z| \rangle$, over the same strong-field pixels in Fig.~\ref{Fig7}(d). In addition, we compute a scalar proxy for the vertical Poynting flux as $S_{z} = (1/4\pi) V_{\rm h} B_{\rm LOS}^{2}$ and plot its spatial average, $\langle S_{z} \rangle$, in Fig.~\ref{Fig7}(e). The error bars associated with $\langle V_{\rm h} \rangle$, $\langle |\omega_z| \rangle$, and $\langle S_{z} \rangle$ represent the spatial root-mean-square dispersion within the selected strong-field pixels at each time step.

The time series in Figs.~\ref{Fig7}(c)--(e) show enhancements in $\langle V_{\rm h} \rangle$, $\langle |\omega_z| \rangle$, and $\langle S_{z} \rangle$ before the peak times of the recurrent coronal brightenings. The green horizontal lines in Figs.~\ref{Fig7}(b)--(e) mark the corresponding $1\sigma$ reference levels, defined as one standard deviation of each time series over the plotted interval. Enhancements in $\langle V_{\rm h} \rangle$, $\langle |\omega_z| \rangle$, and $\langle S_{z} \rangle$ above their corresponding $1\sigma$ levels appear approximately 2--4~min prior to each brightening (consistent with the Alfv\'en propagation time from the photosphere to the corona -- see Section \ref{dis2}). In particular, the enhancements in $\langle S_{z} \rangle$ occur approximately 2~min before S1 and approximately 4~min before S2 and S3. In contrast, the variations in $\langle B_{\rm LOS} \rangle$ remain within the nominal HMI noise level of 10~G for the 45 s line-of-sight magnetograms \citep{Liu2012}, with no corresponding pre-brightening enhancement. The $\langle |\omega_z| \rangle$ time series shows clear pre-brightening enhancements, particularly before S1 and S3, while the enhancement before S2 is less pronounced. For the pre-S1 interval, the enhancement in $\langle |\omega_z| \rangle$ is clearly associated with the rotational flow pattern identified from the vector velocity maps in Sect.~\ref{res3b}. These results indicate that the recurrent coronal brightenings are preceded by co-temporal enhancements in the horizontal speed, unsigned vertical vorticity, and the vertical Poynting-flux proxy within the strong-field footpoint region, whereas the mean line-of-sight magnetic-field strength remains comparatively stable, showing no corresponding pre-brightening enhancement, consistent with the absence of detectable flux emergence or cancellation at the footpoint region.

\begin{figure*}[htbp]
    \centering
    \newlength{\lefthalfwidth}
    \setlength{\lefthalfwidth}{0.40\textwidth}

    \newlength{\righthalfwidth}
    \setlength{\righthalfwidth}{0.58\textwidth}

    \newlength{\hmiiheight}
    \setlength{\hmiiheight}{0.325\textheight}

    \newlength{\figdheight}
    \setlength{\figdheight}{0.20\textheight}

    \newlength{\figaheight}
    \setlength{\figaheight}{0.21\textheight}

    \newlength{\figbheight}
    \setlength{\figbheight}{0.315\textheight}

    \newlength{\innervsep}
    \setlength{\innervsep}{0.01cm}

    \newlength{\figdshift}
    \setlength{\figdshift}{ 0.9cm}   

    \begin{minipage}[c]{\lefthalfwidth}
        \centering
        \begin{overpic}[height=\hmiiheight,
                        keepaspectratio]{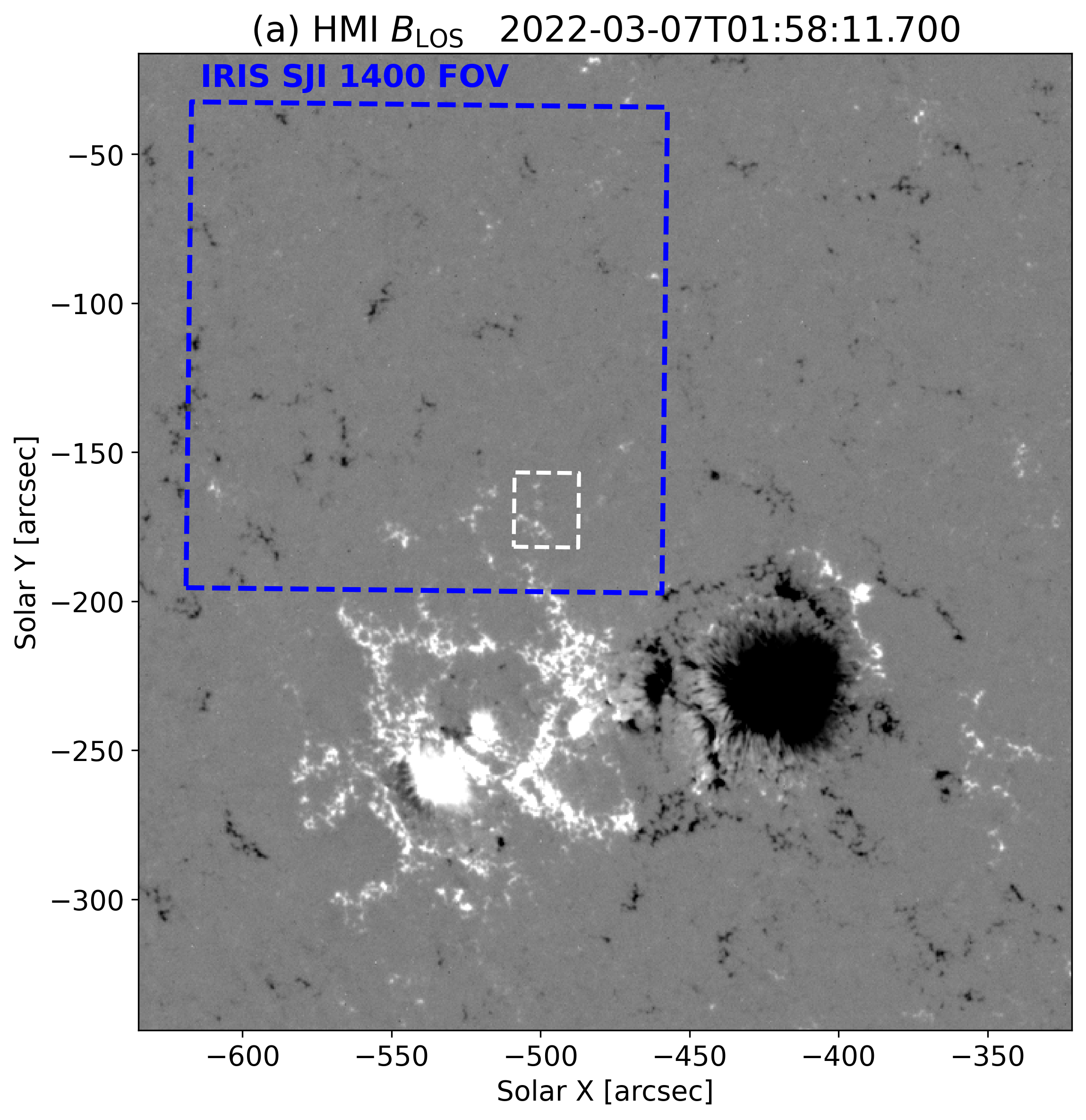}
        \end{overpic}

        \vspace{\innervsep}

        \hspace*{\figdshift}%
        \begin{overpic}[height=\figdheight,
                        keepaspectratio]{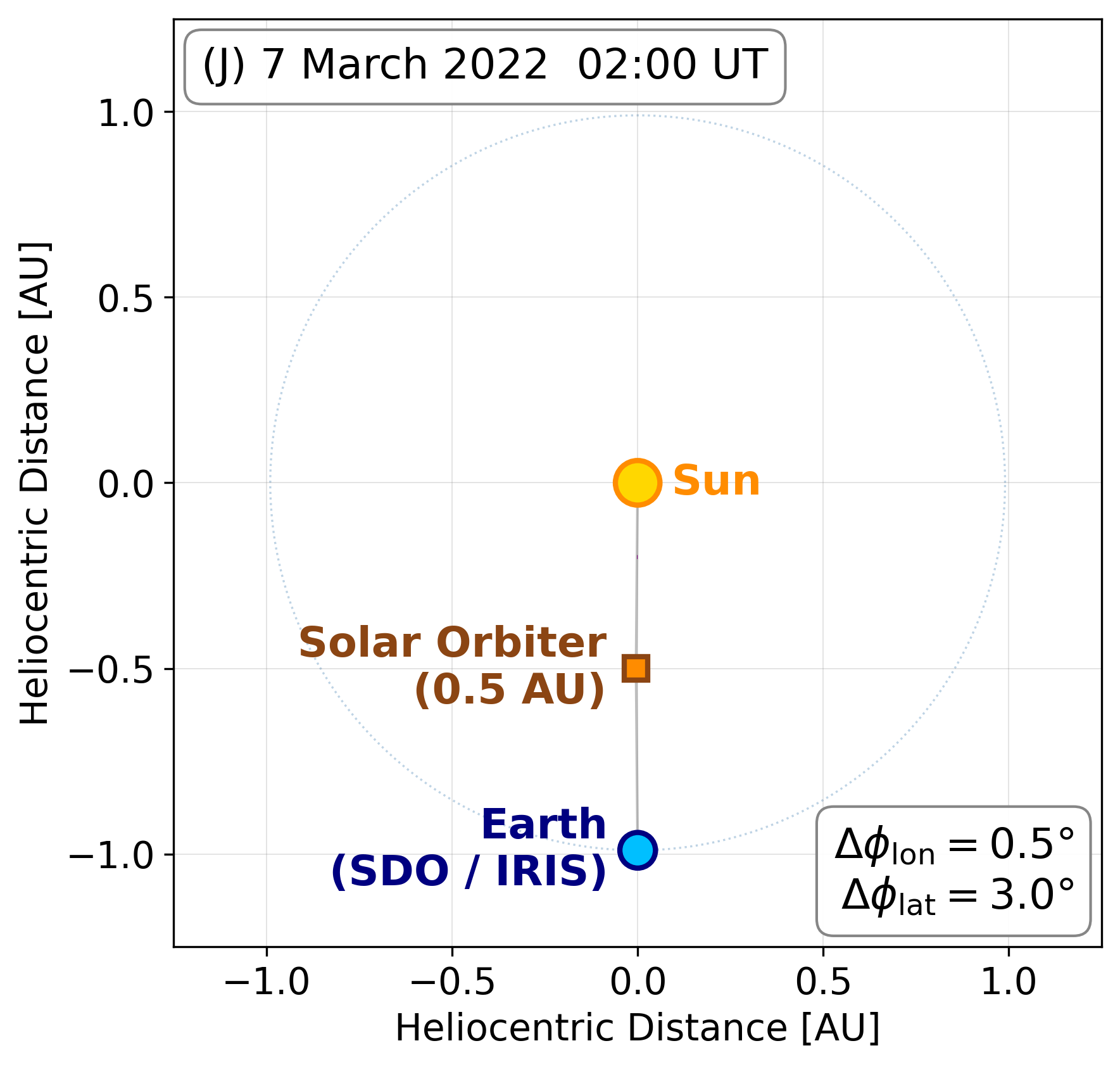}
        \end{overpic}
    \end{minipage}
    \hfill
    \begin{minipage}[c]{\righthalfwidth}
        \centering
        \raisebox{0.0cm}{%
            \begin{overpic}[height=\figaheight,
                            keepaspectratio]{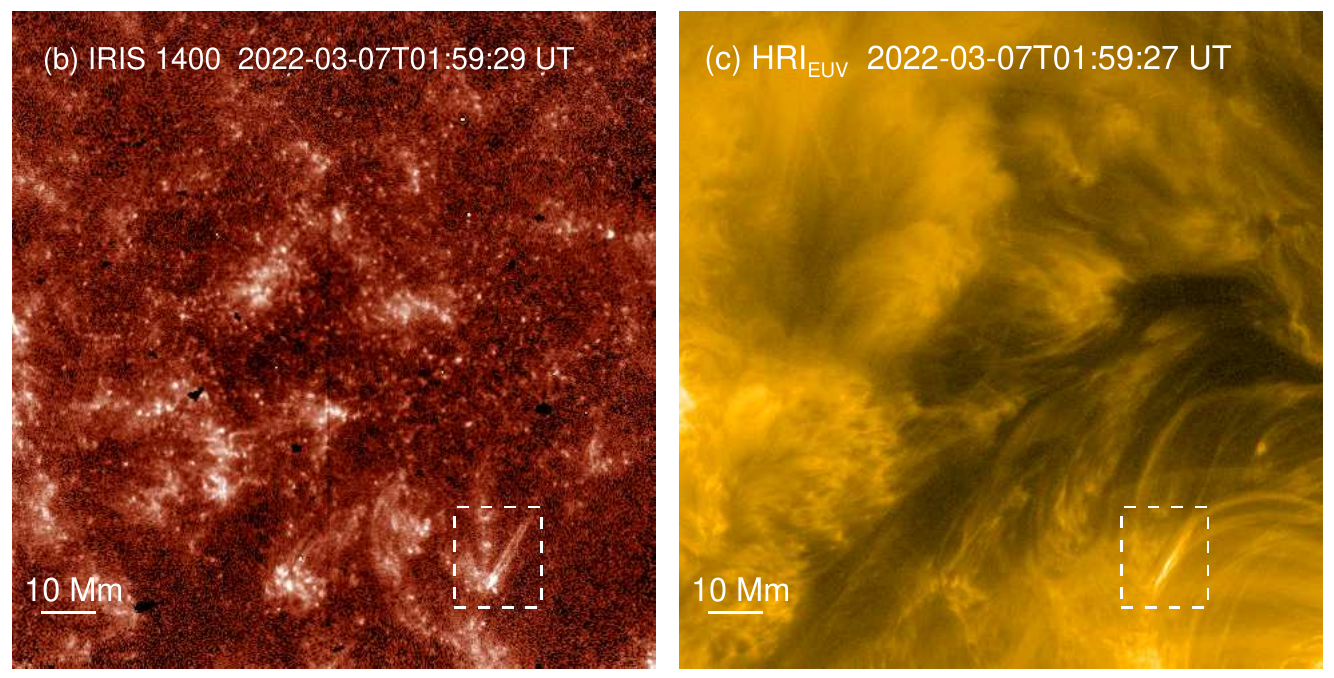}
            \end{overpic}
        }

        \vspace{0.3cm}

        \begin{overpic}[height=\figbheight,
                        keepaspectratio]{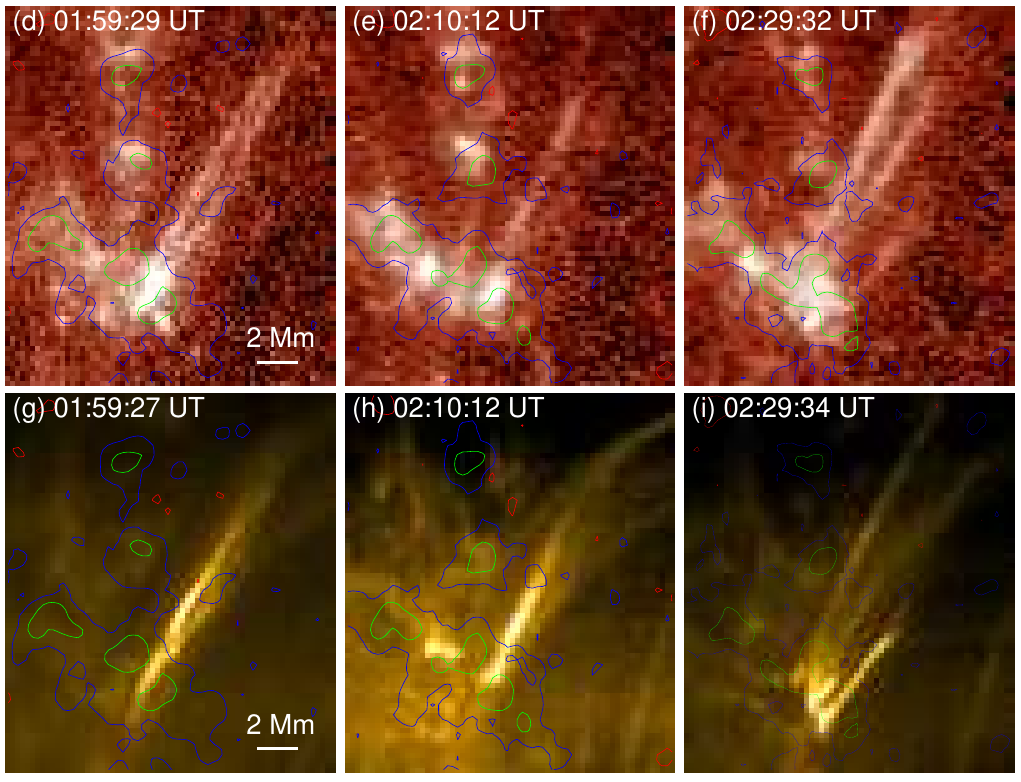}
            \put(15,77){\textbf{S1}}
            \put(48,77){\textbf{S2}}
            \put(81,77){\textbf{S3}}
        \end{overpic}
    \end{minipage}

    \caption{Overview of a coronal feature exhibiting recurrent brightenings at the periphery of NOAA AR~12960. (a)~HMI $B_{\mathrm{LOS}}$ magnetogram of AR~12960. The blue dashed rectangle outlines the field of view (FOV) of the IRIS SJI 1400~\AA\ observations. (b)~IRIS SJI 1400~\AA\ and (c)~HRI$_{\mathrm{EUV}}$ images covering the same FOV. The white dashed rectangle outlines the region of interest (ROI) in which the recurrent brightenings occur. (d--f)~IRIS SJI 1400~\AA\ snapshots of the ROI near the peak times of the three recurrent brightenings, S1, S2, and S3, respectively. The images are overlaid with HMI $B_{\mathrm{LOS}}$ contours at $+20$~G (blue), $-20$~G (red), and $+100$~G (green). (g--i)~Same as panels (d--f), but showing the corresponding HRI$_{\mathrm{EUV}}$ images. (j)~Position of Solar Orbiter on 2022 March 7 at a heliocentric distance of approximately $0.5$~AU and a longitudinal separation of approximately $0.5^{\circ}$ from the Sun--Earth line.}
    \label{Fig1}
\end{figure*}

\begin{figure*}[htbp]
    \centering
    \begin{subfigure}{0.438\textwidth}
        \centering
        \begin{overpic}[width=\textwidth]{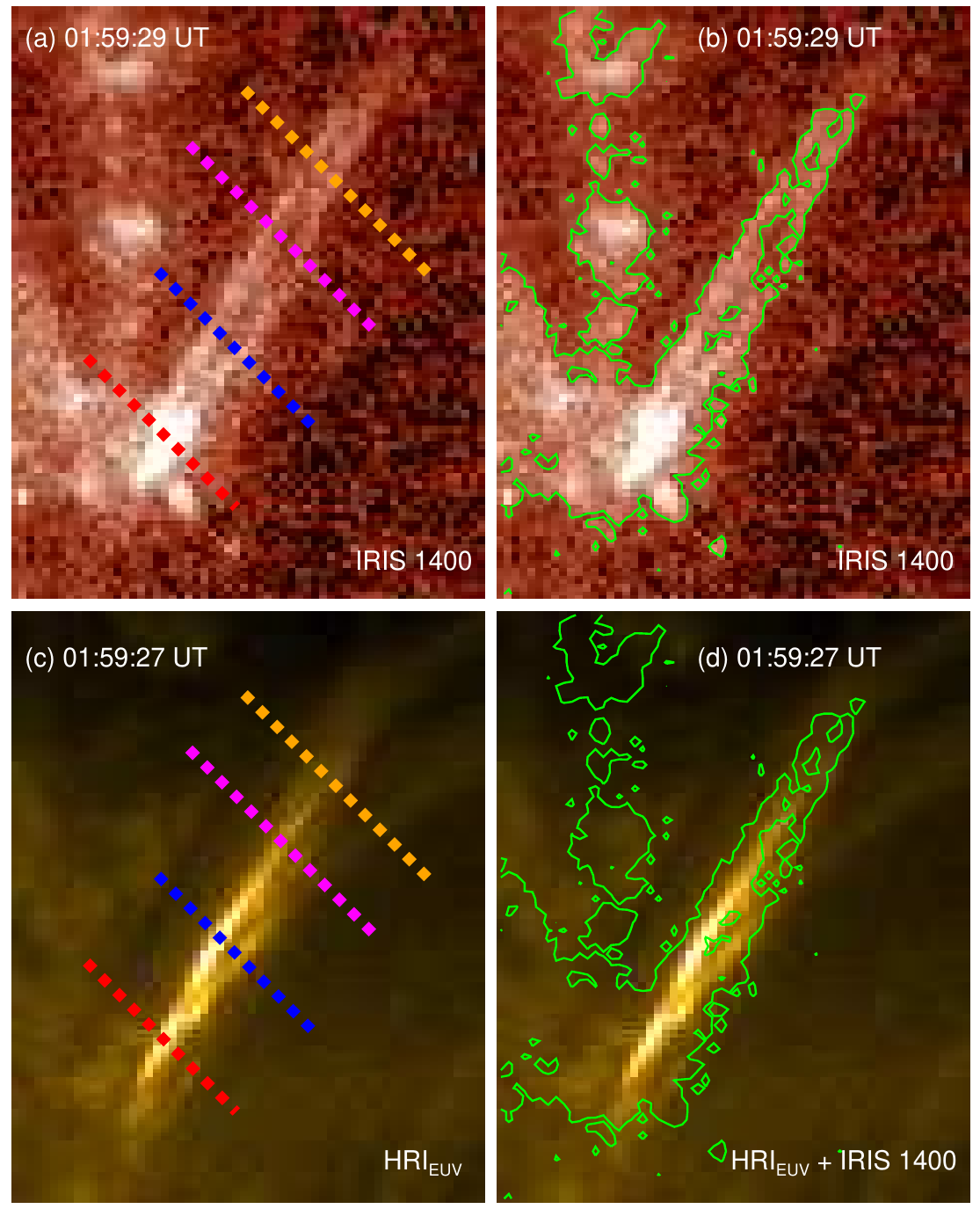}
        \end{overpic}
    \end{subfigure}
    \hfill
    \begin{subfigure}{0.53\textwidth}
        \centering
        \begin{overpic}[width=\textwidth]{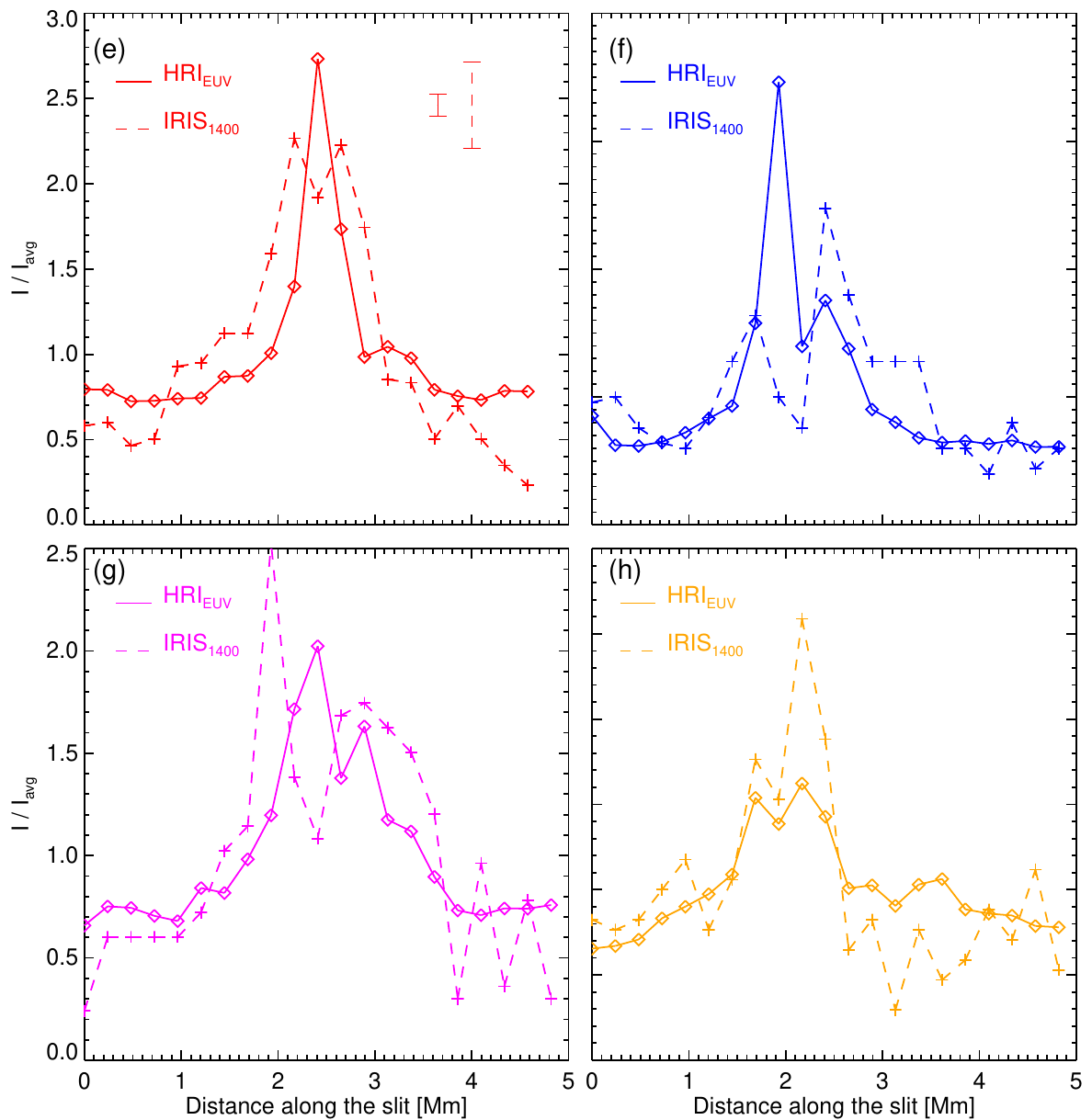}
        \end{overpic}
    \end{subfigure} 
    \caption{Structural comparison of S1 observed in IRIS SJI~1400~\AA\ and HRI$_{\rm EUV}$ images. (a) IRIS SJI~1400~\AA\ image taken near the peak of S1. (b) Same IRIS SJI~1400~\AA\ image with green contours outlining the brightening structure, obtained using an intensity threshold of 7~DN to delineate the enhanced emission. (c) HRI$_{\rm EUV}$ image at the corresponding time. (d) Same as panel~(c), with the IRIS SJI~1400~\AA\ contours from panel~(b) overlaid to highlight the spatial correspondence between the two channels. Four slits placed across S1 are indicated by dashed lines of different colors in (a) and (c). The corresponding cross-sectional intensity ($I/I_{\rm avg}$) profiles along these slits are shown in (e--h), with the color coding of the profiles matching the colors of the corresponding slits in (a) and (c). The representative mean error bars of the normalized intensities for HRI$_{\rm EUV}$ and IRIS SJI~1400~\AA\ are shown in panel~(e).}
\label{Fig2}
\end{figure*}

\begin{figure*}
    \centering
    \begin{overpic}[width=0.999\textwidth]{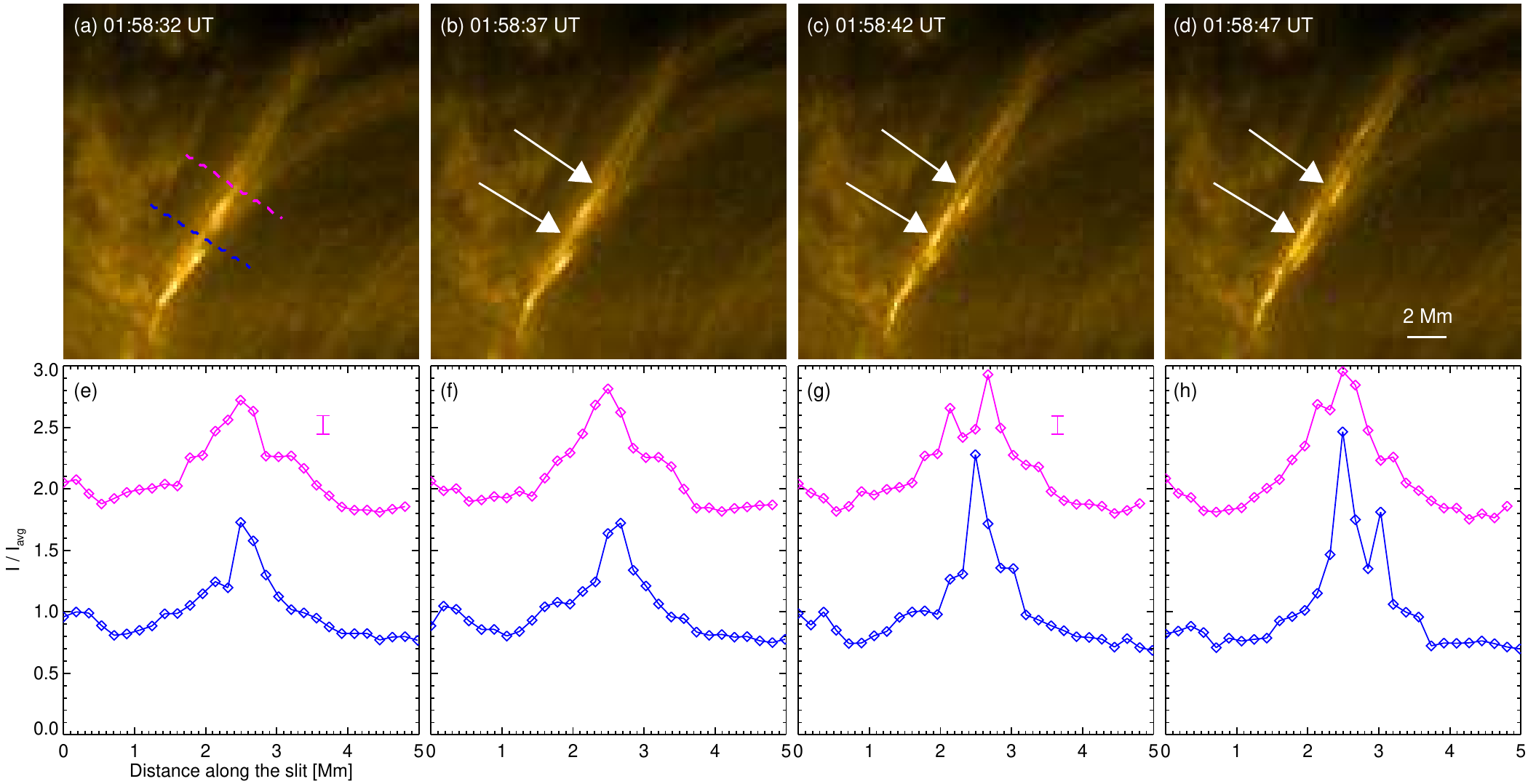}
    \end{overpic}
    \caption{Evidence for the unwinding of the braided structure. (a–d) Successive HRI$_{\rm EUV}$ snapshots showing the temporal evolution of the twisted structure. Slits are placed at the locations of apparent braided knots in panel (a), and arrows indicate these positions in the subsequent panels (b–d). (e–h) Corresponding cross-sectional intensity profiles extracted along the slits. The transition from a single-peaked profile (f) to a double-peaked profiles (g \& h) is consistent with the separation of strands during the unwinding of the braided structure. A representative mean error bar of the normalized intensity for HRI$_{\rm EUV}$ is shown in panels (e) and (g). The associated movie is available online.}
    \label{Fig3}
\end{figure*}

\begin{figure*}[htbp]
    \centering

    \begin{subfigure}{0.30\textwidth}
        \centering
        \begin{overpic}[width=\textwidth]{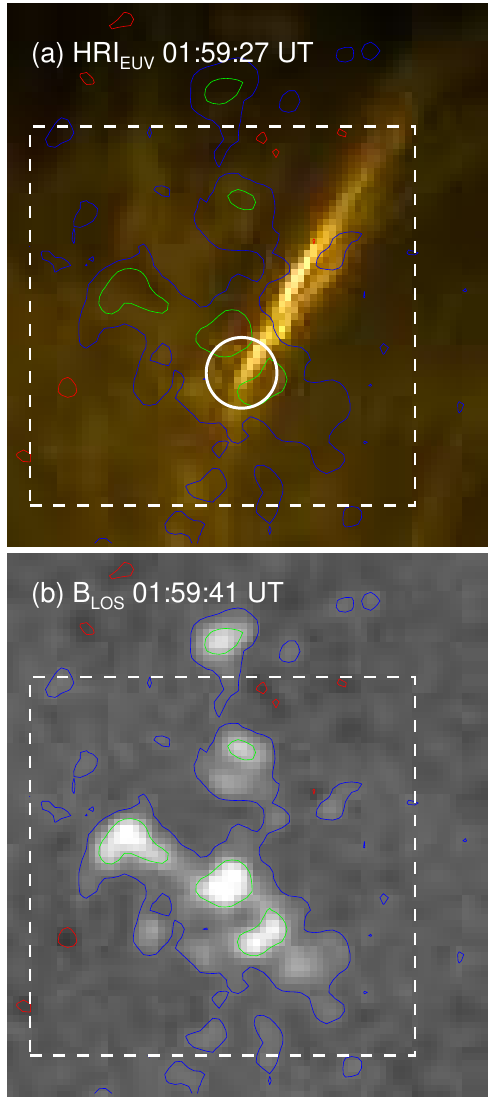}
        \end{overpic}
    \end{subfigure}
    \hspace{0.1cm}
    \begin{subfigure}{0.65\textwidth}
        \raisebox{0.3cm}{%
        \vbox{%
        \begin{subfigure}{0.49\textwidth}
            \centering
            \begin{overpic}[width=\textwidth]{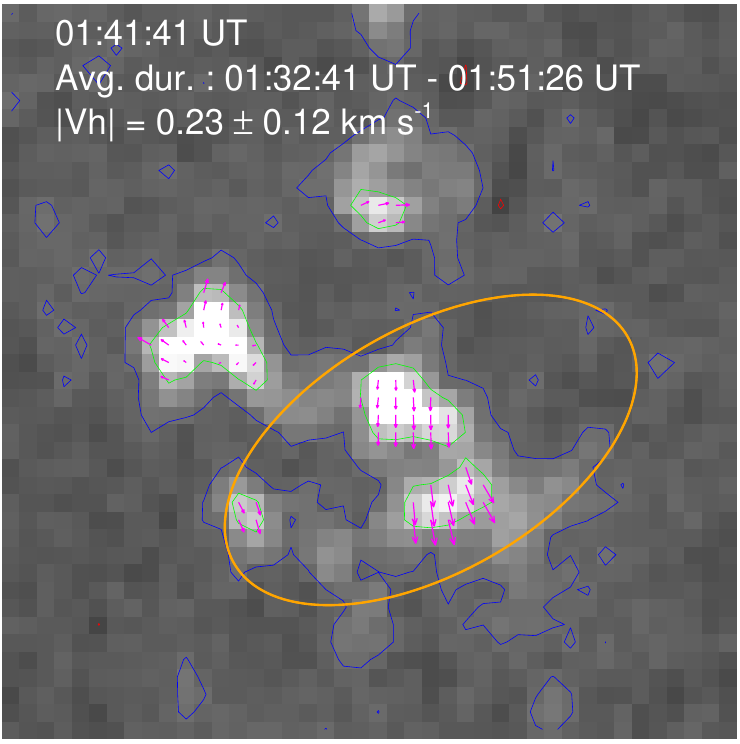}
                \put(2,94){\color{white}\scriptsize\bfseries (c)}
            \end{overpic}
        \end{subfigure}
        \begin{subfigure}{0.49\textwidth}
            \centering
            \begin{overpic}[width=\textwidth]{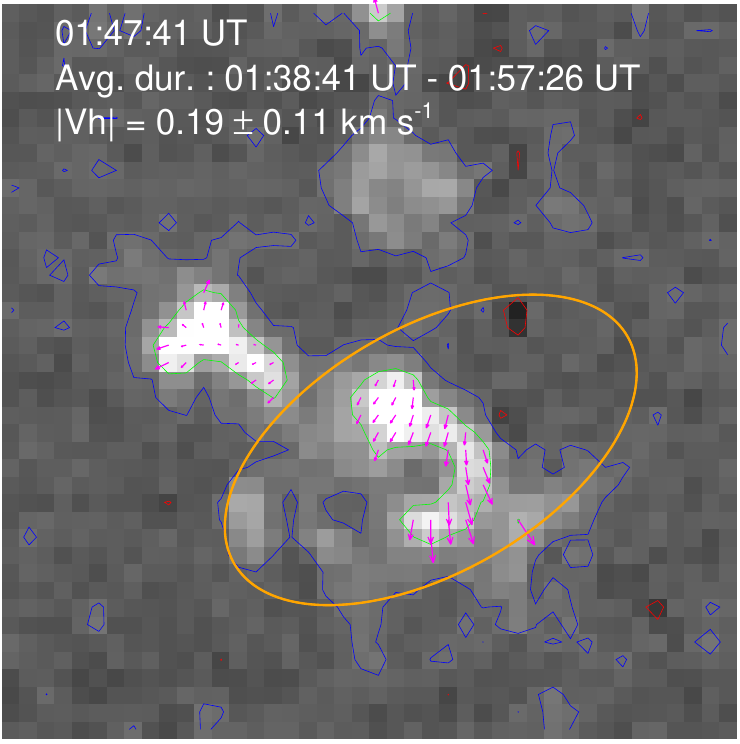}
                \put(2,94){\color{white}\scriptsize\bfseries (d)}
            \end{overpic}
        \end{subfigure} \\
        \begin{subfigure}{0.49\textwidth}
            \centering
            \begin{overpic}[width=\textwidth]{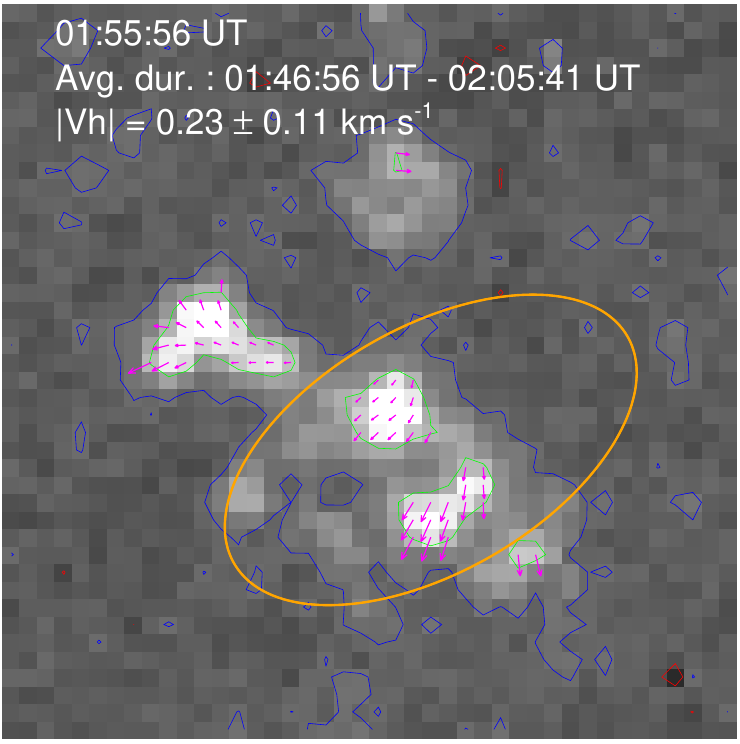}
                \put(2,94){\color{white}\scriptsize\bfseries (e)}
            \end{overpic}
        \end{subfigure}
        \begin{subfigure}{0.49\textwidth}
            \centering
            \begin{overpic}[width=\textwidth]{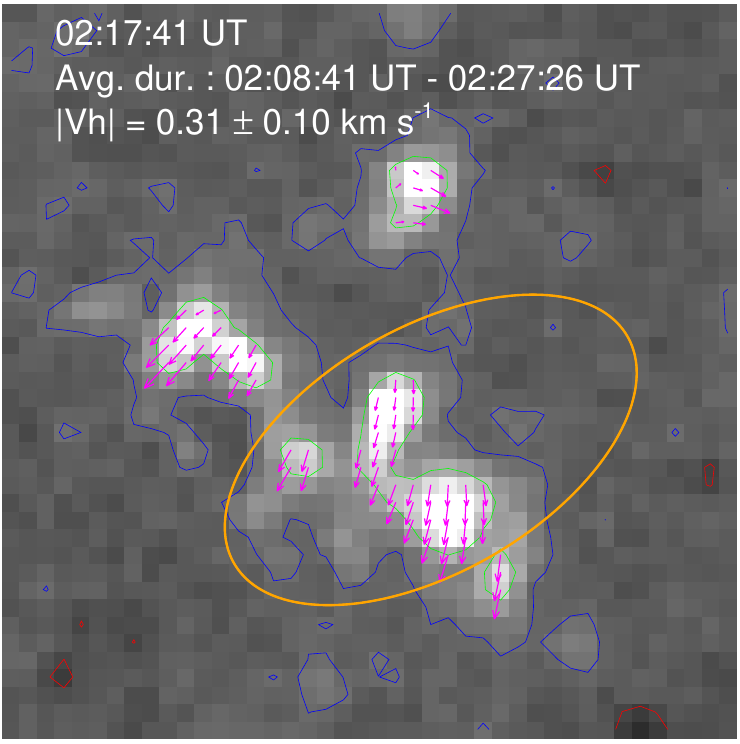}
                \put(2,94){\color{white}\scriptsize\bfseries (f)}
            \end{overpic}
        \end{subfigure}
        }}
    \end{subfigure}

    \caption{Random photospheric motions and horizontal velocities inferred using DAVE. (a)~HRI$_{\mathrm{EUV}}$ image obtained near the peak of S1, overlaid with HMI $B_{\mathrm{LOS}}$ contours at $+20$~G (blue), $-20$~G (red), and $+100$~G (green). (b)~Corresponding HMI $B_{\mathrm{LOS}}$ magnetogram overlaid with the same contours as in panel~(a). The white dashed rectangles in panels~(a) and~(b) outline the field of view over which DAVE was applied. (c--f)~HMI $B_{\mathrm{LOS}}$ magnetograms at different times, overlaid with horizontal velocity vectors averaged over 20~min and displayed within the green contours. Within the footpoint region marked by the orange ellipse, strong positive-polarity magnetic flux elements exhibit apparently random motions, including repeated merging and separation. Each panel shows the magnetogram observation time, the interval over which the horizontal velocity vectors were averaged, and the mean $V_h$ within the regions enclosed by the green contours. The white circle in panel~(a) marks the circular aperture of radius $1$~Mm, centered on the loop footpoint, over which the flow properties shown in Fig.~\ref{Fig7} were spatially averaged.}
\label{Fig4}
    \label{Fig4}
\end{figure*}

\begin{figure*}[htbp]
\centering

\begin{subfigure}[b]{0.33\textwidth}
\centering
\begin{overpic}[width=\textwidth]{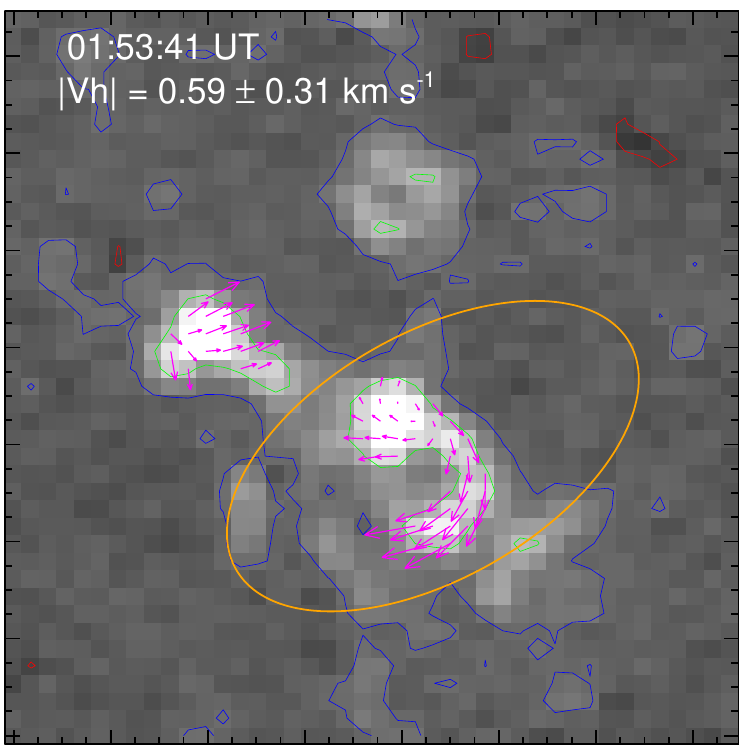} 
\put(2,92.5){\textcolor{white}{\scriptsize\bfseries (a)}}
\end{overpic}
\end{subfigure}
\begin{subfigure}[b]{0.33\textwidth}
\centering
\begin{overpic}[width=\textwidth]{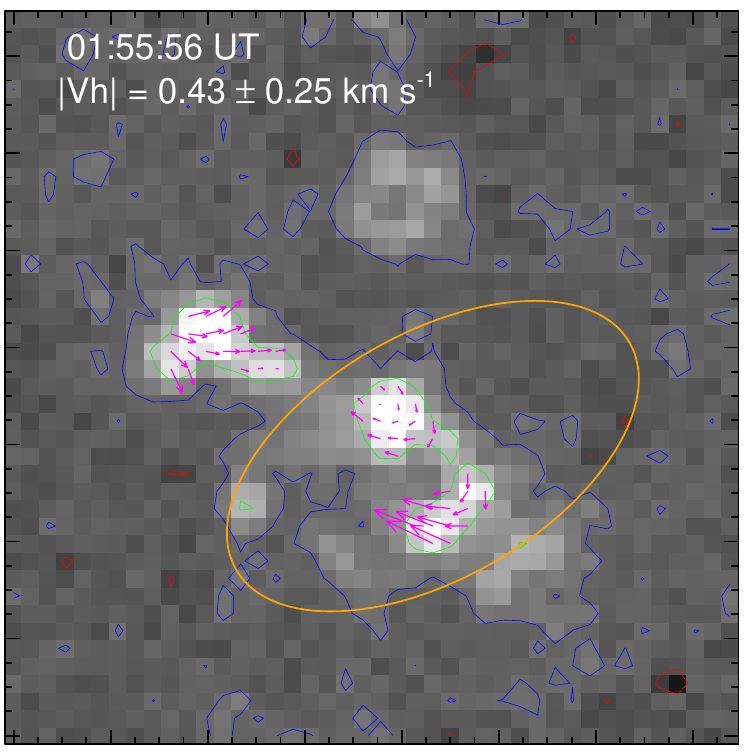} 
\put(2,92.5){\textcolor{white}{\scriptsize\bfseries (b)}}
\end{overpic}
\end{subfigure}
\begin{subfigure}[b]{0.33\textwidth}
\centering
\begin{overpic}[width=\textwidth]{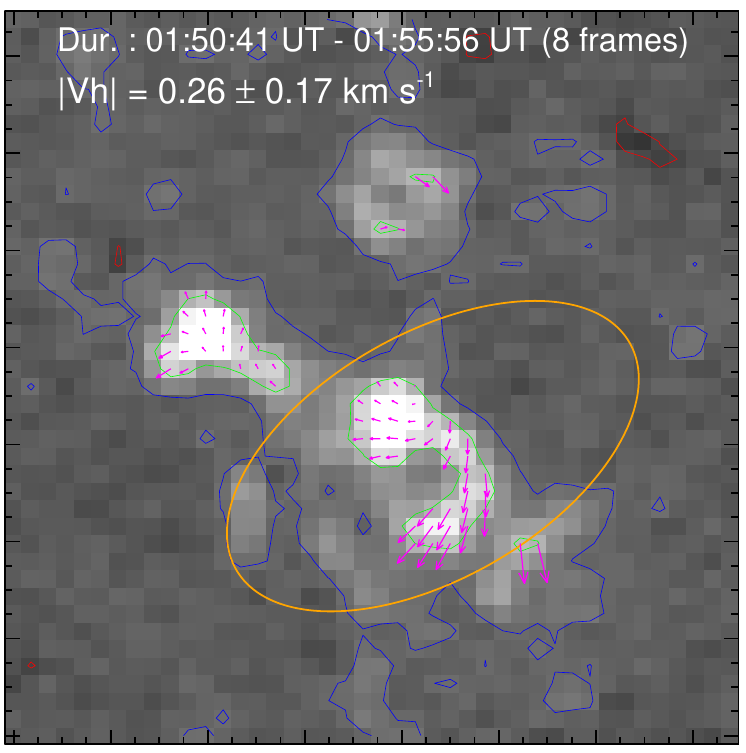} 
\put(2,92.6){\textcolor{white}{\scriptsize\bfseries (c)}}
\end{overpic}
\end{subfigure}
    \caption{Rotational photospheric motions in the footpoint region prior to S1. (a, b)~ Instantaneous horizontal velocity vectors overlaid on the corresponding HMI $B_{\mathrm{LOS}}$ magnetograms at two different times prior to the coronal brightening of S1. The velocity field is shown only within the $B_{\mathrm{LOS}} \geq 100$~G contour region. The orange ellipse, enclosing the apparent footpoints of the S1 feature, shows a predominantly rotational flow pattern within the magnetic-network element. (c) Horizontal velocity field averaged over 6~min (8 frames at a cadence of 45~s). The rotational flow pattern remains evident after temporal averaging over 6~min.}
    \label{Fig5}
\end{figure*}

\begin{figure*}[htbp]
\centering
\begin{subfigure}[t]{0.325\textwidth}
    \centering
    \includegraphics[width=\textwidth]{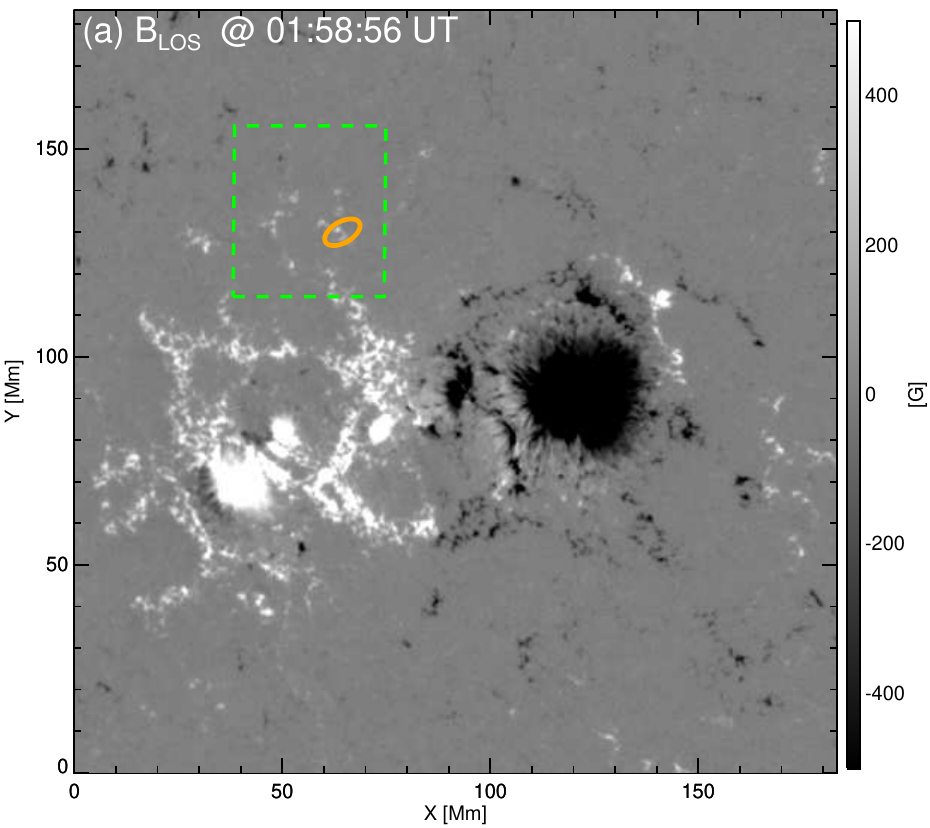}
\end{subfigure}
\begin{subfigure}[t]{0.305\textwidth}
    \centering
    \includegraphics[width=\textwidth]{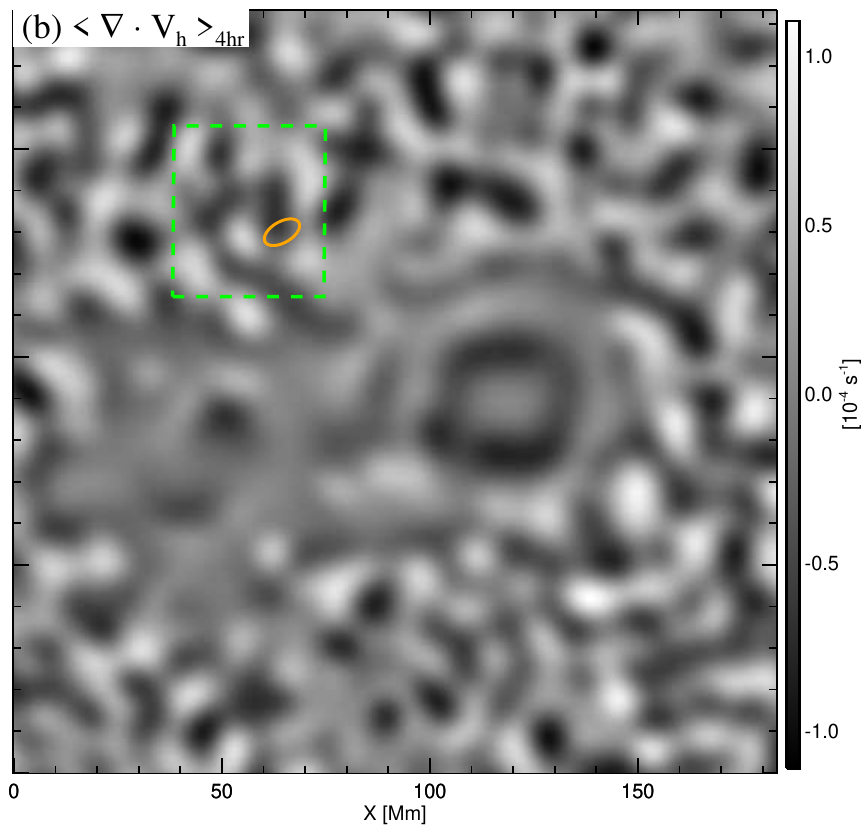}
\end{subfigure}
\begin{subfigure}[t]{0.285\textwidth}
    \centering
    \includegraphics[width=\textwidth]{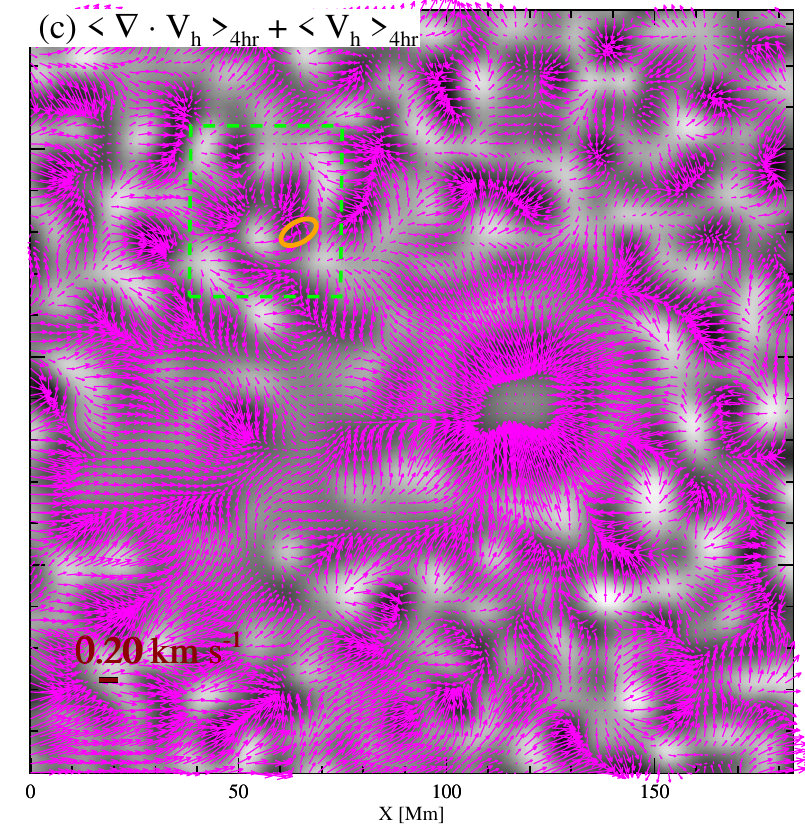}
\end{subfigure}

\hspace*{0.02\textwidth}%
\resizebox{0.90\textwidth}{!}{%
\begin{minipage}{\textwidth}
\centering
\begin{subfigure}[t]{0.326\textwidth}
    \centering
    \includegraphics[width=\textwidth]{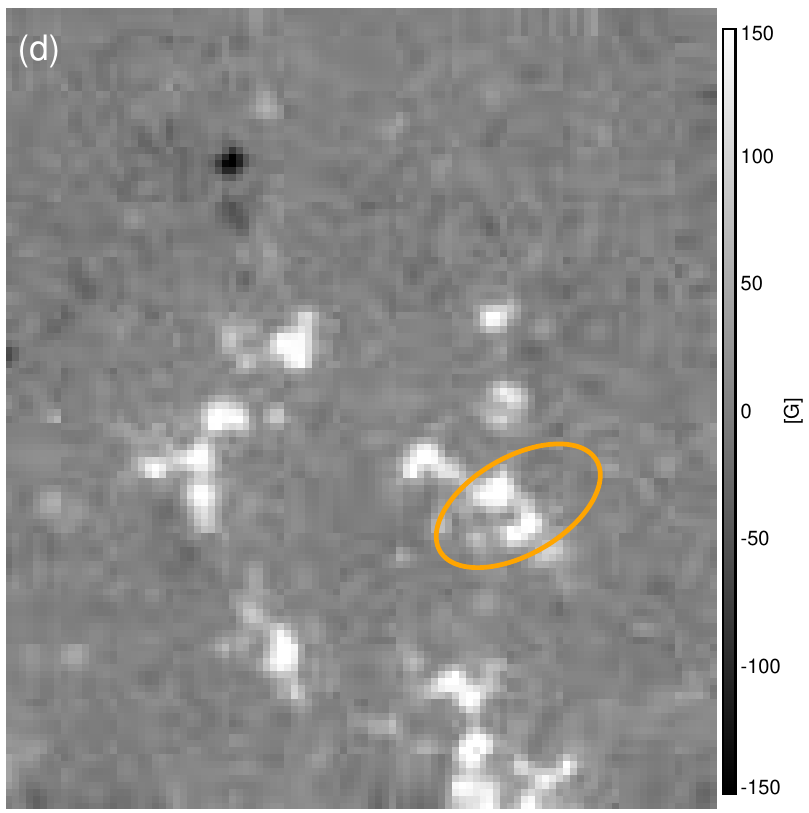}
\end{subfigure}\hspace{0.016\textwidth}
\begin{subfigure}[t]{0.293\textwidth}
    \centering
    \includegraphics[width=\textwidth]{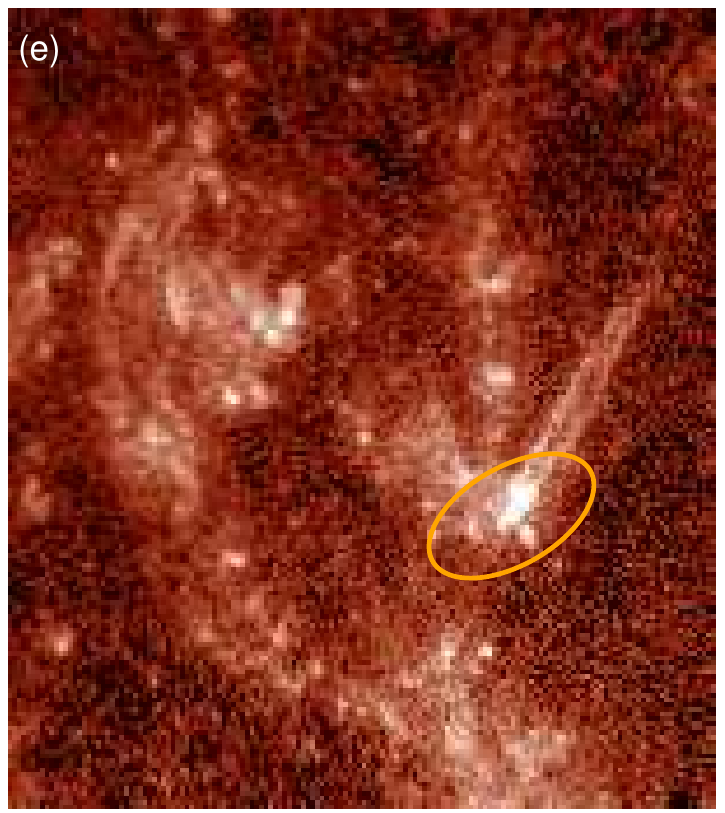}
\end{subfigure}\hspace{0.042\textwidth}
\begin{subfigure}[t]{0.293\textwidth}
    \centering
    \includegraphics[width=\textwidth]{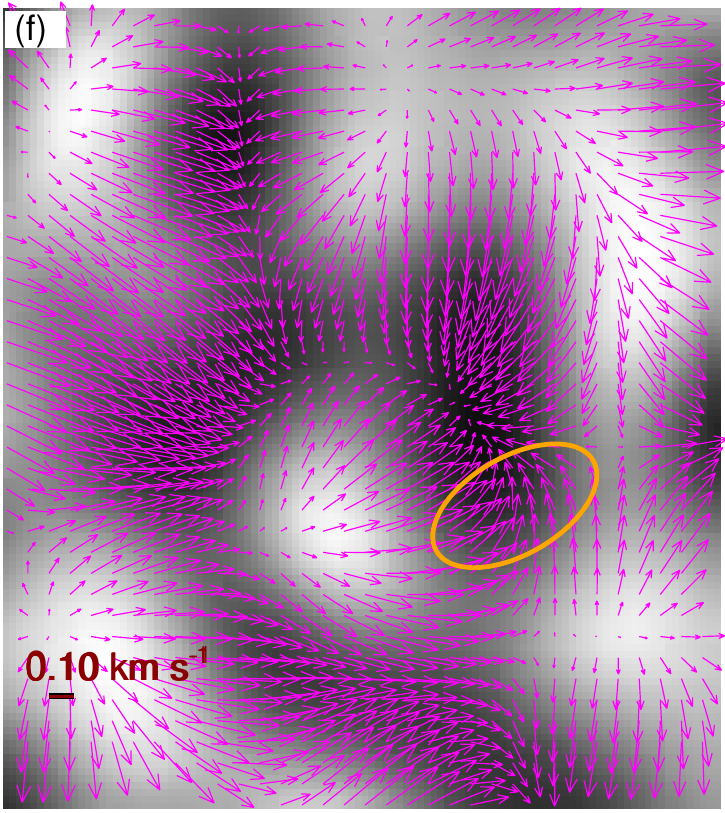}
\end{subfigure}
\end{minipage}%
}

\caption{Overview of the photospheric large-scale flow field and magnetic environment of the footpoint region. (a)~HMI line-of-sight magnetogram, $B_{\rm{LOS}}$, showing the footpoint region (orange ellipse), corresponding to the field of view shown in Figs.~\ref{Fig4} and~\ref{Fig5}. (b)~Four-hour time-averaged horizontal divergence map over the interval 00:30--04:30~UT, showing the supergranular flow pattern. Bright and dark regions indicate divergence and convergence lanes, respectively. (c)~Four-hour time-averaged horizontal velocity vectors overlaid on the divergence map shown in (b). (d)~Close-up view of the HMI $B_{\rm{LOS}}$ map within the green dashed rectangle marked in (a)--(c), enclosing the footpoint region. (e)~IRIS SJI 1400~\AA\ image of the same field of view as (d). (f)~Same as (c), but zoomed to the green dashed rectangle to emphasize the flow directions within the footpoint region. The footpoint region lies within a supergranular convergence lane that is co-spatial with the strong magnetic flux concentration in (d) and the bright transition-region network in (e).}
\label{Fig6}
\end{figure*}

\begin{figure}[htbp]
    \centering
    \begin{overpic}[width=88mm]{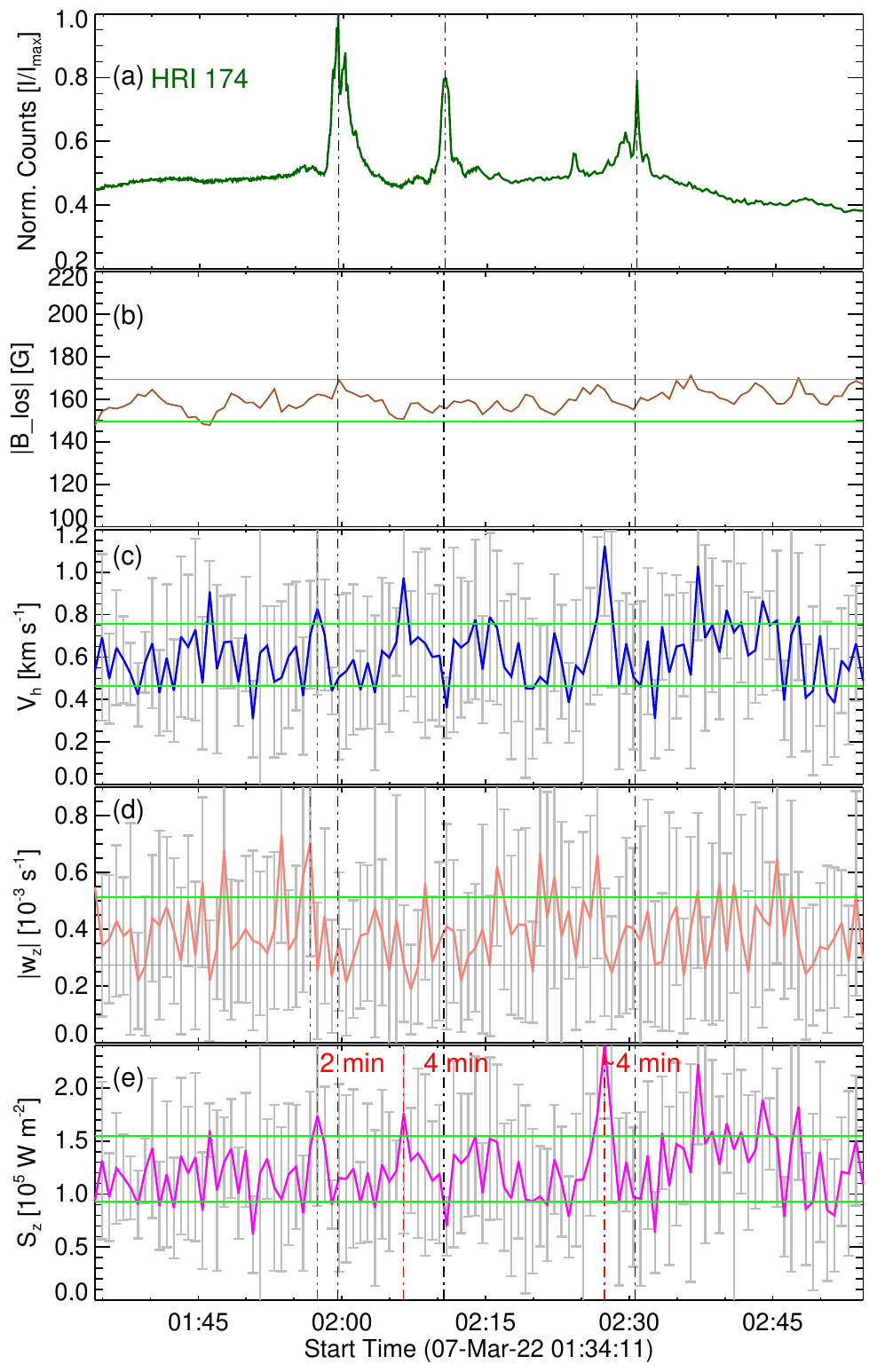}
    \end{overpic}
        \caption{Temporal evolution of coronal emission and photospheric flow-related quantities. (a)~Light curve of the HRI$_{\rm EUV}$ intensity showing the three recurrent brightenings S1, S2, and S3. (b)~Temporal variations of the mean $B_{\rm LOS}$ within the $|B_{\rm LOS}| \geq 100$~G region in the FOV indicated by the white circle in Fig.~\ref{Fig4}(a). (c)--(e)~Temporal variations of the spatially averaged horizontal speed ($ V_{\rm h}$), unsigned vertical vorticity ($|\omega_z|$), and proxy for the vertical Poynting flux ($S_{z}$) derived from the DAVE velocity field over the same strong-field region. The horizontal green lines in panels~(b)--(e) indicate the $1\sigma$ reference levels of the respective time series ($mean \pm 1\sigma$). Enhancements in panels~(c)--(e) above the corresponding $1\sigma$ levels appear approximately 2--4~min prior to each brightening.}
    \label{Fig7}
\end{figure}

\begin{figure*}[htbp]

\begin{subfigure}[b]{0.26\textwidth}
\centering
\begin{overpic}[width=\textwidth]{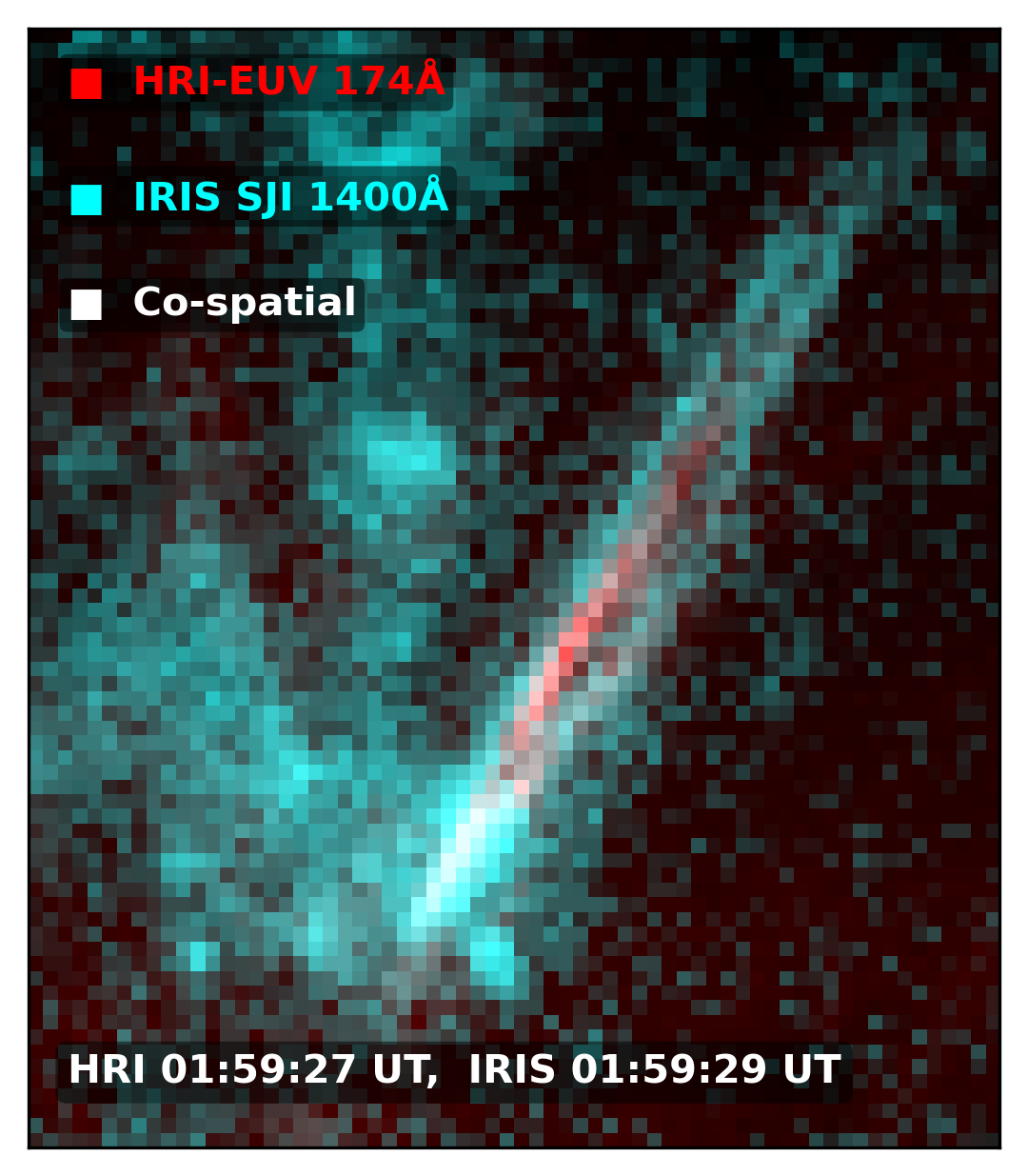}
\put(25,99.9){\textcolor{black}{\scriptsize\bfseries (a) RGB composite}}
\end{overpic}
\end{subfigure}
\hspace{0.1cm}
\begin{subfigure}[b]{0.37\textwidth}
\centering
\begin{overpic}[width=\textwidth]{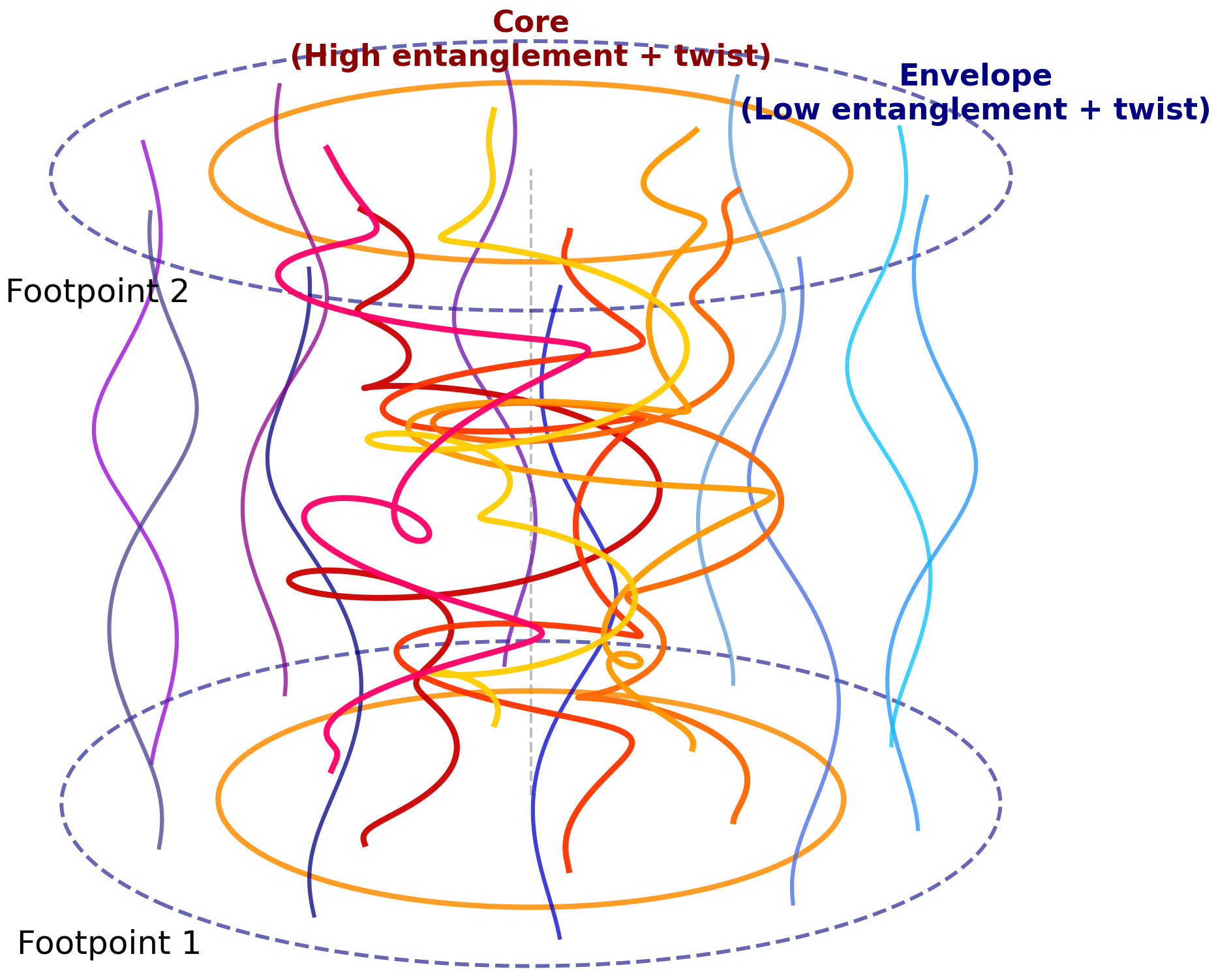}
\put(25,81){\textcolor{black}{\scriptsize\bfseries (b) Loop structure}}
\end{overpic}
\end{subfigure}
\begin{subfigure}[b]{0.34\textwidth}
\centering
\begin{overpic}[width=\textwidth]{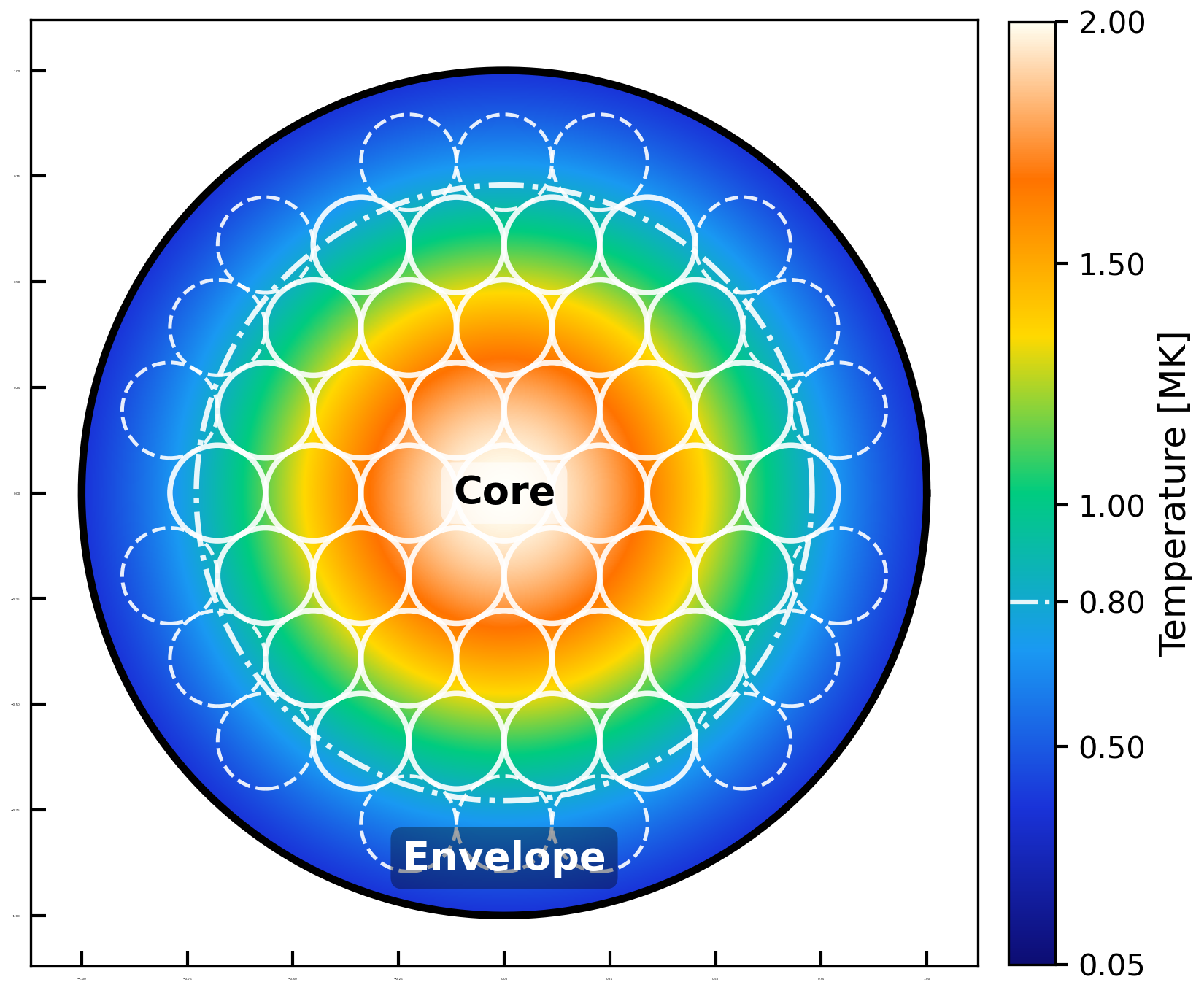}
\put(25,85){\textcolor{black}{\scriptsize\bfseries (c) Loop cross-section}}
\end{overpic}
\end{subfigure}
    \caption{Schematic interpretation of a braided loop. (a)~RGB composite of near-simultaneous HRI$_{\rm EUV}$ and IRIS SJI 1400~\AA\ images, showing hot coronal strands (red) apparently enveloped by cooler transition-region emission (cyan). (b)~Schematic representation of a multistranded loop structure depicting Parker-type magnetic braiding, with greater magnetic complexity in the core than in the surrounding envelope. The degrees of braiding and twist decrease radially outward from the loop axis, potentially leading to stronger Ohmic dissipation and higher temperatures in the core than in the envelope. (c)~Schematic cross-section of the loop showing a hot core ($0.8$--$2$~MK) and a cooler envelope ($0.05$--$0.08$~MK). Solid and dashed circles represent the core and envelope strands, respectively. The cross-sectional dimensions, loop length, and individual strand diameters are not drawn to scale.}
\label{Fig8}
\end{figure*}

\section{Discussion}
\label{dis}

Parker's magnetic braiding theory \citep{Parker1972, Parker1983, Parker1988} provides one of the most significant proposed mechanisms to explain coronal heating in complex flux bundles such as coronal loops. However, the relative paucity of direct observational signatures of magnetic braiding \citep{Cirtain2013, Chitta2022}, with reported detections largely confined to loops associated with flux ropes or overlying chromospheric filamentary structures, suggests that braiding may represent only one of several contributing mechanisms to coronal heating \citep{Parnell2012}. 

Moreover, as noted by \citet{Pontin2017}, the observational signatures of a braided magnetic field are inherently difficult to detect owing to line-of-sight projection effects, the limited spatial resolution of current instrumentation, and the transient nature of the associated energy release. Thus, a complete observational picture of Parker-type magnetic braiding remains elusive.  

In this study, we report multi-wavelength observations of an uncommon, complex loop system that exhibits observational signatures consistent with Parker-type magnetic braiding. The large-scale magnetic connectivity shown in Appendix~\ref{app1} indicates that the braided loop system is most likely rooted within the active-region magnetic field, with no clear observational evidence for a direct connection to the adjacent quiescent filament channel. These observations raise several intriguing questions concerning the braided fine structure and heating of the loop, the potential coupling between photospheric motions and coronal energy release, and whether the energy injected from the photosphere is sufficient to sustain coronal temperatures. We address these topics in the following subsections.

\subsection{Multi-thermal fine structure of the loop}
\label{dis1}

\subsubsection{Hot core and cool envelope}

Our observations show a fine structure of the heated loop with a hotter core and a cooler envelope. The co-aligned IRIS SJI~1400~\AA, HRI$_{\rm EUV}$~174~\AA, and AIA observations of S1 reveal a thermally stratified loop system spanning a temperature range of $\sim$0.05--2~MK. The spatial relationship between these temperature components provides the basis for understanding the fine structure of the loop system. The overlays of IRIS SJI~1400~\AA\ emission contours on the HRI$_{\rm EUV}$ images (Figs.~\ref{Fig2}a--b) consistently show that the hot coronal emission is spatially compact and confined to the central region of the broader, cooler transition-region emission. 

This morphology of a hot, narrow core surrounded by a broader, cool envelope is further confirmed by the RGB composite images constructed from near-simultaneous observations in these two passbands (Fig.~\ref{Fig8}a) and by the four independent cross-sectional cuts across the loop system (Figs.~\ref{Fig2}e--h), where the IRIS SJI~1400~\AA\ intensity profile is consistently broader than the HRI$_{\rm EUV}$ profile at most slit positions. Furthermore, the profiles exhibit more than one intensity peak, and the peak locations and separations differ between the two passbands, indicating that the spatial morphology is qualitatively consistent with a multi-stranded loop picture \citep{Warren2002, Peter2013}. 

The combination of multi-thermal and multi-stranded loop structure reflects a radially stratified heating rate within the loop bundle, as illustrated schematically in Figs.~\ref{Fig8}(b) and~\ref{Fig8}(c). The apparent visibility of magnetic braiding across different temperature regimes remains an open question. It is also unclear why clearly discernible braided structures are observed only in a limited number of coronal loops, despite the availability of high-spatial-resolution observations near $\sim$1~MK with HRI$_{\rm EUV}$.

\subsubsection{Degree of braiding in core and envelope}

In the framework of Parker-type magnetic braiding \citep{Parker1988}, convective footpoint motions braid the magnetic field lines of the loop, building up magnetic stress and forming current sheets where this stress is released through reconnection \citep{Rappazzo2008}. The released magnetic energy is subsequently thermalized, whether through Ohmic dissipation, viscous dissipation of reconnection outflows, or other mechanisms \citep[e.g.,][]{Armstrong2011,Longcope2009}. We propose that the degree of field-line misalignment, and consequently the associated energy release, is greater in the core of the loop bundle, where unwinding signatures of loop strands are observed in HRI$_{\rm EUV}$ (Fig.~\ref{Fig3}), and decreases radially outward toward the envelope.

Since braided magnetic fields with higher degrees of field-line twist and entanglement are associated with stronger current concentrations and greater energy release rates \citep{Parker1988, Bingert2011}, this radially decreasing magnetic complexity provides a plausible explanation for the observed temperature gradient from the hot core ($\sim$0.8--2~MK) to the cool envelope ($\sim$0.05--0.08~MK), as illustrated in Fig.~\ref{Fig8}(c). This picture is consistent with the 3D MHD numerical simulation of braided loop relaxation by \citet{Pontin2017}, in which the more strongly deformed and braided strands in the core are preferentially heated, while the peripheral strands remain comparatively laminar and cooler.

More recently, \citet{Pontin2026} introduced net-zero twist through oppositely directed vortex flows at the loop footpoint and found that strong current-density and squashing-factor concentrations preferentially develop in the loop core, further supporting the proposed picture. One possible explanation is that the core of the loop is rooted in strong-field concentrations with higher vorticity, and therefore experiences stronger injection of magnetic stress and braiding complexity, while the surrounding envelope may be rooted toward the peripheries of these regions, where the vorticity is weaker \citep{2012A&A...539A...1Y}. An alternative explanation for the high entanglement and the hot central core could be two closely lying adjacent loop bundles that become mutually braided with each other, forming strong current sheets at the center of the combined loop system, analogous to the 3D MHD simulations of \citet{Moortel2006a, Moortel2006b}. However, we do not find observational evidence for two distinct loop systems with clearly separated footpoints or for oppositely directed photospheric vortex flows that would support this scenario (the photospheric driving relevant to our observations is discussed in Sect.~\ref{dis2}).

\subsection{Open questions concerning loop fine structure}

Still, three important questions pertaining to the fine structure and heating of the loop system remain open. We will discuss these in Sects.\,\ref{S:Q.one} to \ref{S:Q.three}

\subsubsection{Simultaneous brightening of core and envelope \label{S:Q.one}}

First, the most fundamental question concerns the physical mechanism responsible for the simultaneous brightening of the hot core and the cool envelope, as evidenced by the co-temporal intensity enhancements in the light curves of the same sub-regions in both HRI$_{\rm EUV}$~174~\AA\ and IRIS SJI~1400~\AA\ (see Appendix~\ref{app4}). Two possible scenarios may be considered to explain the present observations. 

In the first scenario, a single large-scale energy-release event, such as a nanoflare storm \citep{Klimchuk2015}, triggers heating across the entire cross-section of the loop bundle. The near-simultaneous enhancements in the coronal and transition-region emission suggest a common triggering process, while the absence of detectable emission from the loop system in either passband prior to the brightenings (see the space--time plots in Appendix~\ref{app2}) provides no evidence for a pre-existing, observable emitting structure. In this scenario, the magnitude of the heating response at different radial positions may depend on the locally available magnetic free energy, which is expected to be greater in the more highly twisted and entangled core than in the less-entangled envelope. The resulting thermal structure would therefore depend on both the spatial distribution of energy deposition and the subsequent thermodynamic response of the plasma. The larger magnetic free-energy content expected in the highly entangled core provides a plausible explanation for its stronger heating and higher characteristic temperature relative to the cooler envelope. 

In the second scenario, energy is released primarily in the core and subsequently transported radially outward to the envelope. However, cross-field thermal conduction is strongly suppressed in magnetized coronal plasma, making rapid radial energy transport via classical cross-field conduction unlikely. Reconnection associated with the untangling of the highly braided core could, in principle, alter the magnetic connectivity and permit hot plasma to be redistributed along newly reconnected field lines. However, the observed thermal morphology provides no evidence for substantial redistribution of hot plasma into the peripheral envelope. Thus, although reconnection-mediated radial transport cannot be excluded, it does not appear to dominate the observed thermal structuring of the loop system. Radial energy transport via transverse MHD waves \citep{Tom2020} or impulsive Alfv\'enic perturbations propagating from the core toward the envelope strands remains physically plausible but observationally unconfirmed.

\subsubsection{Cross-loop temperature profile\label{S:Q.two}}

Second, it remains unclear whether the rapid decrease in temperature across the loop cross-section from the loop axis outward to the envelope, which serves as a proxy for the radial twist and entanglement profile, is linear or non-linear. The present observations provide no direct measurement of the radial twist or entanglement profile, nor of the radial temperature profile across the loop cross-section. A pixel-by-pixel DEM analysis across the loop width using multiple EUV passbands at high spatial resolution would help constrain the functional form of this temperature gradient and thereby provide a more quantitative test of the proposed braiding structure.

\subsubsection{Heating of the strands\label{S:Q.three}}

Third, it is unclear whether each strand undergoes independent impulsive heating and cooling cycles, as predicted by the nanoflare model \citep{Klimchuk2010, Warren2002}, or whether the strands within the core and envelope behave as collectively coupled structures that respond together to a large-scale energy release event. In particular, it remains an open question whether the envelope strands are heated simultaneously with the core strands through their own weaker braiding, resulting in correspondingly lower temperatures in the envelope relative to the core, or whether their observed cooler emission reflects a different thermodynamic evolution and density response.

While these open questions in Sects.\,\ref{S:Q.one} to \ref{S:Q.three} highlight the complexity of the braiding-driven heating process, the multi-thermal, multi-stranded fine structure and the unwinding signatures co-temporal with the onset of brightenings reported in the present study provide observational support for magnetic braiding as a viable and contributory mechanism for coronal heating in loop systems. The causal connection between the loop brightenings and the photospheric flows at the footpoint region is discussed in Sect.~\ref{dis2}.

\subsection{Photospheric flows and coronal brightenings: A causal link?}
\label{dis2}

The footpoint region of the recurrent brightenings is dominated by positive-polarity magnetic flux (Fig.~\ref{Fig1}) and shows no detectable flux cancellation at the HMI resolution (Fig.~\ref{FigA4}a). However, higher-resolution observations have revealed small-scale, closely spaced opposite-polarity flux elements in regions that appear unipolar in HMI data \citep{Chitta2017, Chitta2023}. Thus, the absence of detectable flux cancellation at HMI resolution does not exclude unresolved small-scale magnetic evolution in the footpoint region.

\subsubsection{Motions at footpoints of braided loop}

Nevertheless, within the resolution of the available HMI observations, the strong positive-polarity flux elements exhibit random motions and repeated merging and separation episodes during the recurrent brightenings. At the same time, the DAVE-derived photospheric quantities show enhancements in the horizontal speed, unsigned vertical vorticity, and the vertical Poynting-flux proxy preceding the recurrent brightenings by approximately 2--4~minutes (Fig.~\ref{Fig7}). 

In particular, for S1 these enhancements are associated with clockwise rotational flows in the footpoint region with spatial and lifetime scales consistent with those of granules. The subsequent coronal response is observed as apparent unwinding of the strands and the onset of an elongated, loop-aligned brightening (Sect.~\ref{res2} and Appendix~\ref{app4}).

Rotational photospheric motions can inject twist and magnetic helicity into an anchored magnetic structure. In a unipolar magnetic region, such motions can generate an azimuthal magnetic perturbation around the vertical magnetic field, which may be transported upward as a torsional Alfv\'{e}n-like disturbance and stored as magnetic stress in the coronal field \citep[e.g.,][]{Wedemeyer2012, Liu2019}. 

\subsubsection{Time delay from photosphere to corona and travel time\label{S:time.delay}}

We assess whether the observed $\sim$2--4~minute lead time of the photospheric enhancements before the coronal brightenings is consistent with the upward propagation of such a disturbance. For this, we estimate analytically the Alfv\'{e}n wave travel time from the HMI Fe~{\sc i} line formation height to the coronal height at which the unwinding and brightening are observed. 

The total propagation path comprises the photosphere (above the Fe~{\sc i} formation height), the chromosphere, the transition region, and the lower corona. The respective thicknesses ${\Delta}h$ are listed in Table\,\ref{T:properties}. The Alfv\'{e}n speed in each layer is given by $V_{\rm A} = B/\sqrt{\mu_0 \rho}$, where $B$ is the local magnetic field strength and $\rho$ is the local mass density. The Alfv\'{e}n crossing time is then simply $t_{\rm{A}}={\Delta}h/V_{\rm A}$. 

To estimate the crossing times we use the mean line-of-sight magnetic field strength of $\sim$160~G measured by HMI over the selected network-field pixels (Fig.~\ref{Fig7}b), together with representative field strengths and mass densities for the overlying atmospheric layers \citep{Soler2025}. The parameters and resulting times $t_{\rm{A}}$ are listed in Table\,\ref{T:properties}. The total estimated Alfv\'{e}n crossing time from the photosphere to the corona is then the sum of the $t_{\rm{A}}$ listed in the table, giving  $\approx 227$~s $\approx 3.8$~min. 

\begin{table}[t]
\caption{Approximate properties of atmospheric layers and resulting Alfv{\'e}n crossing times.}
\label{T:properties}
\begin{tabular}{lcccc}
    \hline
    layer &  $B$ [G] & $\rho$ [kg\,m$^{-3}$] & ${\Delta}h$ [km] & $t_{\rm{A}}$ [s] \\
    \hline
    photosphere        & 160 & $10^{-5}$  &  350 &  78 \\
    chromosphere       &  50 & $10^{-7}$  & 2000 & 142 \\
    transition region  &  15 & $10^{-10}$ &  100 &   1 \\
    lower corona       &  10 & $10^{-12}$ & 5000 &   6 \\
    \hline
\end{tabular}
\end{table}

This is roughly consistent with the observational estimate of $\approx$130~s ($\approx$2~min) by \citet{Liu2019} for the propagation of swirls from the photosphere to chromospheric heights, and with the $\sim$2--4~minute lead time of the photospheric enhancements before the peak of coronal brightenings observed in the present study (Fig.~\ref{Fig7}). 

\subsubsection{Interpretation as torsional Alfv\'enic disturbance}

The coherent rotational flow observed prior to S1, together with the enhancements in $\langle |\omega_z| \rangle$ and $\langle S_{z} \rangle$ and the estimated Alfv\'{e}n wave travel time, supports the interpretation that a torsional Alfv\'{e}nic disturbance driven by photospheric rotational motions propagates upward through the atmosphere and deposits magnetic stress in the coronal loop bundle, which is subsequently released during S1.

Furthermore, the footpoint region is embedded in a magnetic-network region located along a supergranular convergence lane (Fig.~\ref{Fig6}). This location is consistent with the tendency of supergranular flows to advect and concentrate magnetic flux at network boundaries, where persistent downflows, flux clustering, and vortex motions are commonly observed \citep[e.g.,][]{Brandt1988, Attie2009}. This may explain the frequent occurrence of $\langle |\omega_z| \rangle$ enhancements prior to the recurrent coronal brightenings (Fig.~\ref{Fig7}). 

Unambiguous vortical motions of the kind observed prior to S1 are not clearly identifiable before S2 and S3. Still, the recurrent $\langle |\omega_z| \rangle$ enhancements in the footpoint region, which is embedded in the convergence lane of the supergranular flows, suggest that transient vortical motions recur frequently. 

Such motions are expected to inject twist upward into the overlying coronal field, contributing to the magnetic stress buildup and restructuring that ultimately drives the observed recurrent coronal brightenings. As shown by \cite{2012A&A...539A...1Y}, this rotational component of the driving flow provides the dominant contribution to increasing the overlying field complexity (compared with the diverging, curl-free component of the flow).

\subsection{Photospheric energy injection and coronal thermal energy}
\label{dis3}

To assess whether the observed coronal brightening during the unwinding phase can be energetically supported by the photospheric driver, we perform an order-of-magnitude comparison between the injected photospheric energy and the thermal energy of the coronal plasma.

The photospheric energy injection is estimated using the temporal mean of the proxy for the vertical Poynting flux, $S_z \approx 1.2 \times 10^{5}\,\mathrm{W\,m^{-2}}$, as described in Sect.~\ref{res4} and shown in Fig.~\ref{Fig7}(e). The proxy is used over a region of radius $r=1$\,Mm, comparable to the spatial scale of an individual granule. The injection timescale, $\Delta t = 90$\,s, is defined as the duration for which the Poynting-flux proxy remains above its temporal mean prior to the coronal brightening (S1). The total injected energy is therefore $E_{\rm photo}=S_z \,{\pi}r^2\,\Delta t \approx 3.4\times10^{19}\,\mathrm{J}$.

The thermal energy associated with the coronal brightening is estimated from the observed intensity increase. From Fig.~\ref{Fig7}(a), we see that the emission rises by a factor of anout $I_1/I_0=2$. Since the EUV intensity approximately scales as $I\propto n_e^2$, this implies that the density increases by about $n_1/n_0=\sqrt{2}$. Hence, for a typical coronal density of $n_0=10^9\,\mathrm{cm^{-3}}$, the density enhancement would be about $\Delta n_e\approx0.4{\times}10^9\,\mathrm{cm^{-3}}$. After unwinding, the strand separation is $\sim0.5$ to $0.6$\,Mm. Adopting a representative radius $r=0.25$\,Mm and a strand length of $L\approx5$\,Mm, the associated thermal energy can be estimated as $E_{\rm corona}=\tfrac{3}{2}\,\Delta n_e \, k_B T \, {\pi}r^2\,L$ where $k_B$ is the Boltzmann constant and a characteristic temperature $T=1$\,MK is assumed. This yields a thermal energy of the coronal volume of $E_{\rm corona}\approx8.1\times10^{15}\,\mathrm{J}$.

From the above we can estimate the ratio between the injected photospheric energy and the coronal thermal energy. This would be $E_{\rm photo}/E_{\rm corona}\approx10^{3}$. Hence, the photosphere injects roughly three orders of magnitude more energy than what is required as thermal energy in the coronal brightening. This estimate represents an order-of-magnitude comparison based on the observed emission and corresponds to the instantaneous thermal energy content of the plasma. This comparison should be interpreted cautiously because $S_{z}$ is a proxy based on the line-of-sight magnetic field and horizontal velocity, while the true Poynting flux depends on the full vector magnetic and velocity fields \citep[e.g.,][]{Kazachenko2014}. In addition, the thermal-energy estimate does not include conductive and radiative losses (in particular the transition region), and therefore represents a lower limit to the total energy required to produce the brightening. Still, we would consider the energy provided in the photosphere to be more than sufficient to power the coronal brightening.

As a further, independent test of the energy budget, we convert the photospheric vorticity into an estimate of the magnetic free energy associated with footpoint twisting (Appendix~\ref{app:twist}). Over a 225~s episode of enhanced rotational motion preceding the brightening (01:52:56--01:56:41~UT), the implied twist, a spatially and temporally averaged quantity rather than an observed rigid rotation of the loop footpoint, is small, corresponding to average angular displacements of only about $1^{\circ}$ to $4^{\circ}$. Despite this, the associated free magnetic energy reaches $\sim$30--45\% of the coronal thermal energy estimated above, which we show (Appendix~\ref{app:twist}) arises from the quadratic dependence of the free energy on both the twist and the photospheric flux. The measured timing of the twist injection, the Poynting-flux burst, and the peak brightening further supports relatively prompt, footpoint-driven energy transport rather than prolonged storage of magnetic stress.

Furthermore, the brightening is also detected in several AIA channels, including 304~\AA, 171~\AA, 131~\AA, 193~\AA, and 211~\AA, while no clear counterpart is seen in the channels originating from hotter plasma, the AIA 94~\AA\ and 335~\AA\ channels. This suggests that the emission is dominated by transition-region and low-coronal plasma, likely well below $\sim$2 MK. If moderately higher temperatures are included, the thermal-energy estimate would slightly increase, but it would still remain below the photospheric energy estimate by at least two orders of magnitude, reinforcing the conclusion that the observed photospheric driving is energetically capable of sustaining the detected coronal brightening.

We emphasize that the quantitative evidence presented above, the twist energy budget, the enhanced twist injection rate, and the matched timing sequence, was developed specifically for the S1 event, which provides the clearest and most complete set of co-temporal photospheric and coronal diagnostics in our dataset. Establishing a general amplitude threshold across all photospheric enhancements in Fig.~\ref{Fig7} is beyond the scope of the present study. More generally, an enhanced photospheric energy injection does not necessarily guarantee observable coronal emission, as evidenced by several $\sim$1$\sigma$ enhancements in the proxy Poynting flux that are not followed by obvious HRI$_{\rm EUV}$ emission increases (Fig.~\ref{Fig7}). This indicates that the occurrence of observable coronal brightening depends not only on the magnitude and duration of the photospheric driving, but also on the local coronal magnetic connectivity, including how readily a current sheet can form and reconnect in the overlying field \citep{Klimchuk2015,Cosima2026}.

\section{Conclusions}
\label{conc}

Using coordinated observations from Solar Orbiter, IRIS, and SDO, we have presented multi-wavelength observations of a complex loop system originating from a unipolar positive-polarity magnetic region.  This provides strong observational support for a Parker-type magnetic braiding as a mechanism for recurrent coronal heating. 

The strong positive-polarity flux elements at the footpoint region of the braided loop undergo random (rotational) motions. We quantify the associated photospheric twist from the measured vorticity, finding a small net coherent twist and a larger cumulative unsigned rotational activity, indicating mixed-sense, small-scale rotational driving rather than a single large-scale coherent rotation. The rate of this rotational driving is measurably enhanced in the few minutes immediately preceding the apparent unwinding of strands in the loop, which is then followed by a coronal brightening.

The time lag from the enhancements in horizontal velocity, vorticity, and the vertical Poynting-flux proxy to the the peak of all three recurrent coronal brightenings is approximately 2 to 4~minutes. This is consistent with the Alfv{\'e}n crossing time of the injected twist transported from the photospheric rotational motions to the braided coronal loop system in the form of a torsional Alfv\'{e}nic disturbance. Our observations favor a picture of relatively prompt, footpoint-driven energy transport, in which twist is continuously generated at the photospheric footpoint and released promptly upon reaching coronal heights, rather than one requiring prolonged storage at the footpoint or within the corona. The associated twist free energy contributes a non-negligible fraction, roughly 30--45\%, of the independently estimated coronal thermal energy.

Based on the co-aligned data from HRI$_{\rm EUV}$~174~\AA, AIA, and IRIS SJI~1400~\AA, we find the braided loop system to possess a multi-thermal fine structure. There is an inner hot core composed of twisted strands at temperatures of $\sim$0.8--2~MK and an outer cooler envelope at temperatures of $\sim$0.05--0.08~MK. We interpret this radially stratified thermal structure as a consequence of a radially decreasing degree of magnetic entanglement and energy release rate from the loop core to the envelope.

We find a spatially coherent heating of the loop core to $\sim$2~MK  together with an unwinding of braided strands. This supports magnetic braiding as being one possible mechanism for coronal heating in the observed loop system.

The footpoint region of the brightening loop is embedded in a magnetic-network region located along a supergranular convergence lane. This provides a favorable environment for the recurrent generation of vortical motions that repeatedly inject twist and magnetic stress into the overlying coronal field, naturally explaining the recurrent nature of the observed coronal brightenings.

A direct observational validation of magnetic braiding remains inherently difficult \citep{Pontin2017}. With the present multi-wavelength observations, we present a comprehensive case study that supports Parker-type magnetic braiding. Hopefully, future multi-slit spectroscopic observations with the Multi-slit Solar Explorer \citep[MUSE;][]{DePontieu2022} will provide spatially resolved Doppler-shift and line width measurements across the loop cross-section, offering a more definitive test of whether braiding-induced flows are present in coronal loops and how frequently this mechanism operates as a driver of coronal heating.


\begin{acknowledgements} 
Authors thank the referee for constructive comments that improved the quality of the paper. The authors are grateful for the preparatory work by Jamie Gorman, in particular for finding this intriguing feature in the haystack of EUI and IRIS observations. The work of N.V. is supported by the Deutsches Zentrum f{\"u}r Luft und Raumfahrt (DLR; German Aerospace Center) by grant DLR-FKZ 50OU2201. L.P.C. gratefully acknowledges funding by the European Union (ERC, ORIGIN, 101039844). D.P.~gratefully acknowledges support from Universities Australia under the Australia-Germany Joint Research Cooperation Scheme, project ID 57820795.
\end{acknowledgements}

\bibliographystyle{aa} 
\bibliography{ref.bib} 

\begin{appendix}
\nolinenumbers
\section{Twist energy estimation from photospheric vorticity}
\label{app:twist}

\subsection{Rotation angle and injected turns from vertical vorticity}

A simple rigid-body estimate, using an azimuthal speed of about 0.5~km~s$^{-1}$ and a rotating feature of radius 1~Mm, implies a rotation of about $6.8^{\circ}$ corresponding to 0.0191 turns ($vt/2\pi r$) over the 4~minute episode.

A more rigorous estimate uses the local angular velocity ($\Omega$), related to the vertical vorticity ($\omega_z$) by \citep{Tziotziou2023}
\begin{equation}
\begin{split}
\Omega(x,y,t) &\;=\; \tfrac{1}{2}\,\omega_z(x,y,t), \\[2pt]
\text{where}\quad \omega_z &\;=\; \left(\nabla\times\mathbf{V}_h\right)_z \;=\; \frac{\partial v_y}{\partial x} - \frac{\partial v_x}{\partial y}.
\end{split}
\label{eq:omega_z}
\end{equation}
giving the injected rotation angle and number of turns over an interval $[t_1,t_2]$ as
\begin{equation}
\begin{split}
\Delta\theta &\;=\; \int_{t_1}^{t_2}\Omega(t)\,dt, \\[2pt]
N_{\rm turns}(t_1,t_2) &\;=\; \frac{\Delta\theta}{2\pi} \;=\; \frac{1}{4\pi}\int_{t_1}^{t_2}\omega_z(t)\,dt.
\end{split}
\label{eq:theta_N}
\end{equation}

\subsection{Coherent versus incoherent rotational driving}
The spatially-averaged, signed vorticity $\langle\omega_z\rangle(t)$, measured within an $r_{Mm}=1$~Mm aperture centered on the loop footpoint (matching the aperture size adopted for the Poynting-flux proxy), reverses sign frequently rather than maintaining a single, persistent handedness. We note that this behavior may partly reflect measurement uncertainty and unresolved sub-aperture flows, in addition to genuine mixed-sense rotation. We therefore characterize the rotational driving during the observed twist-injection episode (01:52:56--01:56:41~UT) using two complementary quantities.

First, the signed vorticity provides an estimate of the net, coherent rotational displacement,
\begin{equation}
N_{\rm coh}
= \frac{1}{4\pi}
\int_{t_1}^{t_2}\langle\omega_z\rangle dt
= -0.0032\pm0.00064~{\rm turns}~(1.2^{\circ}).
\label{eq:N_coh}
\end{equation}

Second, the unsigned vorticity quantifies the cumulative rotational activity within the aperture,
\begin{equation}
N_{\rm inc}
= \frac{1}{4\pi}
\int_{t_1}^{t_2}\langle|\omega_z|\rangle dt
= 0.0098\pm0.00052~{\rm turns}~(3.5^{\circ}).
\label{eq:N_inc}
\end{equation}
Both values are consistent with the same order of magnitude as the simple rigid-body estimate above ($6.8^{\circ}$). Importantly, $|N_{\rm coh}|\ll N_{\rm inc}$ confirms that most of the local rotational driving cancels upon spatial averaging, as expected for a population of independently rotating, mixed-handedness sub-structures, rather than a single, large-scale coherent rotation, qualitatively consistent with the small-scale braided or tangled magnetic morphology inferred from the HRI$_{EUV}$ observations. We use $N_{\rm inc}$ as an order-of-magnitude proxy for the rotational driving of a collection of independently evolving magnetic substructures.

\subsection{Free energy of a weakly-twisted flux tube}

For a cylindrical flux tube of radius $a$, length $L$ with constant axial field $B_z$, a weak uniform twist of $N$ turns induces an azimuthal field component $B_\phi(r)=q\,rB_z$ \citep{Lundquist1951,Burlaga1988}, where $q\,(=2\pi N/L)$ is the angular rotation of a magnetic field line per unit axial length $L$, giving a free (excess) magnetic energy relative to the untwisted configuration,
\begin{equation}
\Delta E \;=\; \frac{1}{8\pi}\int_V B_\phi^2\,dV \;=\; \frac{\pi^2}{4}\,\frac{N^2a^4B_z^2}{L},
\label{eq:free_ene}
\end{equation}
(valid in the weak-twist limit $qa\ll1$). We evaluate equation~\ref{eq:free_ene} using two models corresponding to the coherent and cumulative rotational measures above.

\paragraph{(a) Coherent single-flux-tube model}
The entire measured photospheric flux within the aperture, $\Phi=\pi a^2B_z=4.50\times10^{18}$~Mx, is assumed to thread one uniformly twisted tube over a loop segment of length $L=15$~Mm, twisted by $N_{\rm coh}$:
\begin{equation}
E_{\rm coh} \;=\; \frac{N_{\rm coh}^2\,\Phi^2}{4L} \;\approx\; 3.5\times10^{15}\ {\rm J}.
\label{eq:E_coh}
\end{equation}
This rests on flux conservation between the photosphere and the coronal loop segment, representing an idealized limit in which all flux within the aperture winds coherently.

\paragraph{(b) Incoherent multi-strand model}
Motivated by the small-scale braiding picture, the aperture instead hosts $N_s=A/(\pi a_s^2)\approx16$ independent strands of HRI-resolved radius $a_s\approx250$~km, each twisted independently with random handedness by $N_{\rm inc}$. Since free energy is positive ($\propto B_\phi^2\ge0$) regardless of twist sign, the strand energies add, giving
\begin{equation}
E_{\rm inc} \;=\; N_s\,\frac{\pi^2N_{\rm inc}^2a_s^4B_s^2}{4L} \;=\; \frac{\pi A\,a_s^2B_s^2N_{\rm inc}^2}{4L} \;\approx\; 2.6\times10^{15}\ {\rm J},
\label{eq:E_inc}
\end{equation}
where $B_s=163$~G is the aperture-mean field and $A=\pi r_{Mm}^2=3.14\times10^{16}$~cm$^2$. This model relies on $a_s$ at the HRI resolution limit and approximates the strand-internal field by $B_s$.

\subsection{Comparison with the coronal thermal energy requirement}

\begin{table}[ht]
\caption{Energy budget for the S1 brightening.}
\label{tab:energy_budget}
\centering
\begin{tabular}{lc}
\hline\hline
Quantity & Value \\
\hline
$N_{\rm coh}$ (signed)                        & $-0.0032 \pm 0.00064$ \\
$N_{\rm inc}$ (unsigned)                      & $0.0098 \pm 0.00052$ \\
$\Phi$ (aperture flux)                        & $4.50\times10^{18}$~Mx \\
$\langle B\rangle$ (aperture mean field)      & $163$~G \\
\hline
$E_{\rm coh}$ (coherent)                      & $3.5\times10^{15}$~J \\
$E_{\rm inc}$ (incoherent)                    & $2.6\times10^{15}$~J \\
$E_{\rm photo}$ (Poynting flux)         & $3.4\times10^{19}$~J \\
$E_{\rm corona}$ (coronal thermal energy)     & $8.1\times10^{15}$~J \\
\hline
$E_{\rm coh}/E_{\rm corona}$                  & $0.43$ \\
$E_{\rm inc}/E_{\rm corona}$                  & $0.32$ \\
$E_{\rm photo}/E_{\rm corona}$                & $4.2\times10^{3}$ \\
$E_{\rm inc}/E_{\rm photo}$                   & $7.6\times10^{-5}$ \\
\hline\hline
\end{tabular}
\tablefoot{Values are evaluated over the circular photospheric aperture with $r=1$~Mm (Fig.~\ref{Fig4}a), for the twist injection window (01:52:56--01:56:41~UT, 225~s) and the subsequent Poynting flux injection window (01:56:41--01:58:11~UT, 90~s).}
\end{table}

The coherent and incoherent estimates agree to within a factor of $\sim1.3$, both indicating that photospheric rotational motions alone could plausibly supply $\sim$32--43\% of the coronal thermal energy requirement. This should not be read as a direct measurement of the heating fraction supplied by rotation, but as an order-of-magnitude indication of a non-negligible contribution. We note that the vorticity-derived twist and the Poynting-flux proxy quantify physically distinct properties of the same flow, the former isolating the rotational component alone, the latter the total flow speed including shear, compression, and granular motions. Twisting is therefore one specific, energetically minor contributor to the total injected energy traced by $S_z$ ($E_{\rm inc}/E_{\rm photo}\sim10^{-4}$), and the two diagnostics are not expected to peak simultaneously.

\subsection{Time-resolved sequence of twist injection and coronal response}

The observed time-resolved sequence of events is as follows. During the twist-injection episode (01:52:56--01:56:41~UT, 225~s), the mean twist-injection rate is $0.00245\pm0.00028$~turns~min$^{-1}$, compared to $0.00162\pm0.00007$~turns~min$^{-1}$ during the preceding, largely independent quiescent interval (01:41:41--01:52:11~UT), an increase of $\sim$50\% (t-statistic $t=2.8$, corresponding to approximately the 98\% confidence level). This enhanced sub-interval occurs within the longer-lived rotational flow described in Sect.~\ref{res3b}, which remains visible for at least 6~minutes and is therefore a genuine, persistent flow structure rather than a measurement artifact. The 225~s ($\approx$4~min) interval identified here is the specific phase of measurably enhanced twist-injection rate immediately prior to the brightening, not the full duration of the rotational motion, and the driving within it is not uniform but increases toward its end. This twist injection episode is immediately followed by a 90~s enhancement in the local Poynting flux proxy (01:56:41--01:58:11~UT), a distinct diagnostic that captures the total injected flow energy rather than the rotational component alone. We interpret this enhancement as the energetic manifestation of the same intensifying rotational driving measured moments earlier, rather than evidence of a separate, independently stored twist. Peak brightening in HRI$_{\rm EUV}$ follows a further 75~s later (01:59:27~UT), $\approx$2.75~minutes after the onset of the Poynting-flux injection, consistent with our independent estimate of the Alfv\'en wave travel time from the photosphere to the corona ($\approx$3.8~min; Sect.~\ref{S:time.delay}). We therefore favour a picture of relatively fast, footpoint-driven energy transport followed by prompt energy release in the corona, rather than prolonged storage of magnetic stress near the footpoint or within the coronal volume.

\section{Overview of recurrent brightenings as observed by AIA}
\label{app1}
We examine the recurrent brightenings of the loop in different AIA wavelength channels, which helps constrain the temperature of the emitting plasma.
\begin{figure*}[htbp]
    \begin{subfigure}{0.43\textwidth}
        \centering
        \raisebox{0.07cm}{%
        \begin{overpic}[width=0.99\textwidth]{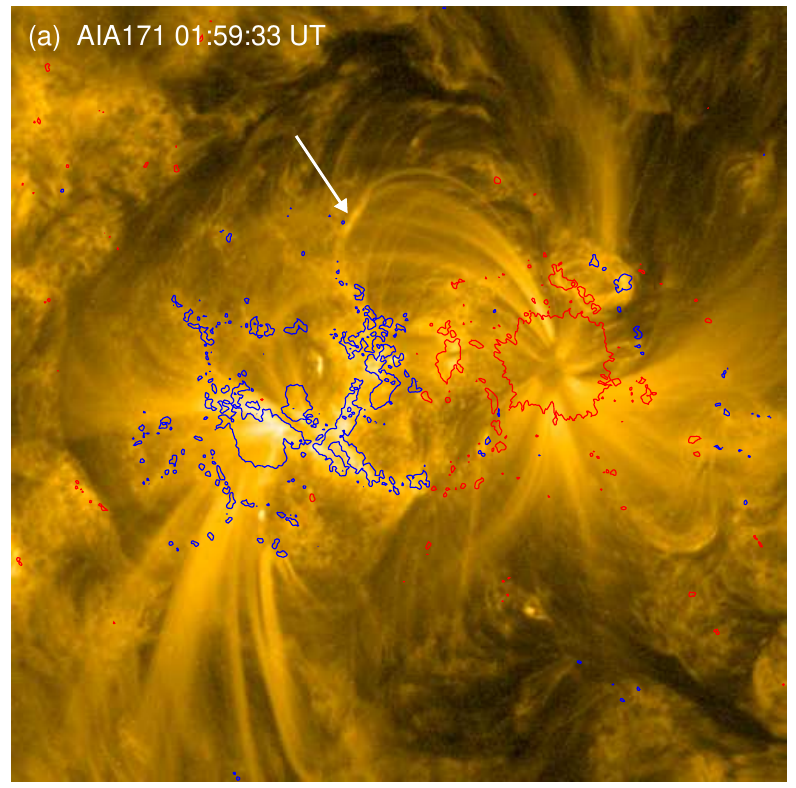}
        \end{overpic}
        }
    \end{subfigure}
    \begin{subfigure}{0.56\textwidth}
        \centering
        \begin{overpic}[width=0.99\textwidth]{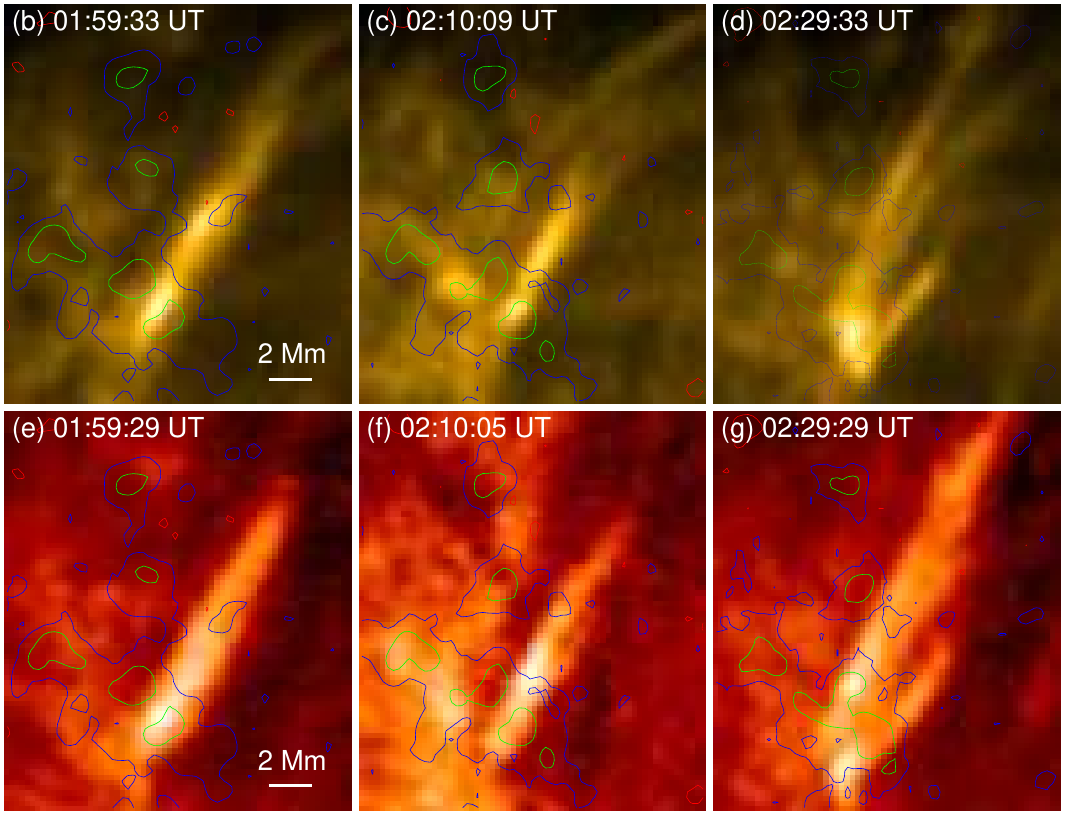}
            \put(15,78){S1}
            \put(49,78){S2}
            \put(82,78){S3}
        \end{overpic}
    \end{subfigure}
    \caption{(a) AIA~171~\AA\ image of NOAA AR~12960, overlaid with HMI $B_{\rm LOS}$ 
contours at $+$250~G (blue) and $-$250~G (red), illustrating the large-scale coronal loop connectivity of the active region. The white arrow indicates the braided 
loop system investigated in this study. (b--d) AIA~171~\AA\ and (e--g) AIA~304~\AA\ images of the same loop system, with the FOV of white dashed rectangle marked in Fig.~\ref{FigA1_a}, taken near the peak times of the three recurrent brightenings S1, S2, and S3, respectively. Panels~(b--g) are overlaid with HMI $B_{\rm LOS}$ contours at $+$20~G (blue), $-$20~G (red), and $+$100~G (green), showing the photospheric magnetic field configuration in the footpoint region of the brightenings.}
    \label{FigA1_b}
\end{figure*}

\begin{figure*}[htbp]
    \centering
    \begin{overpic}[width=0.99\textwidth]{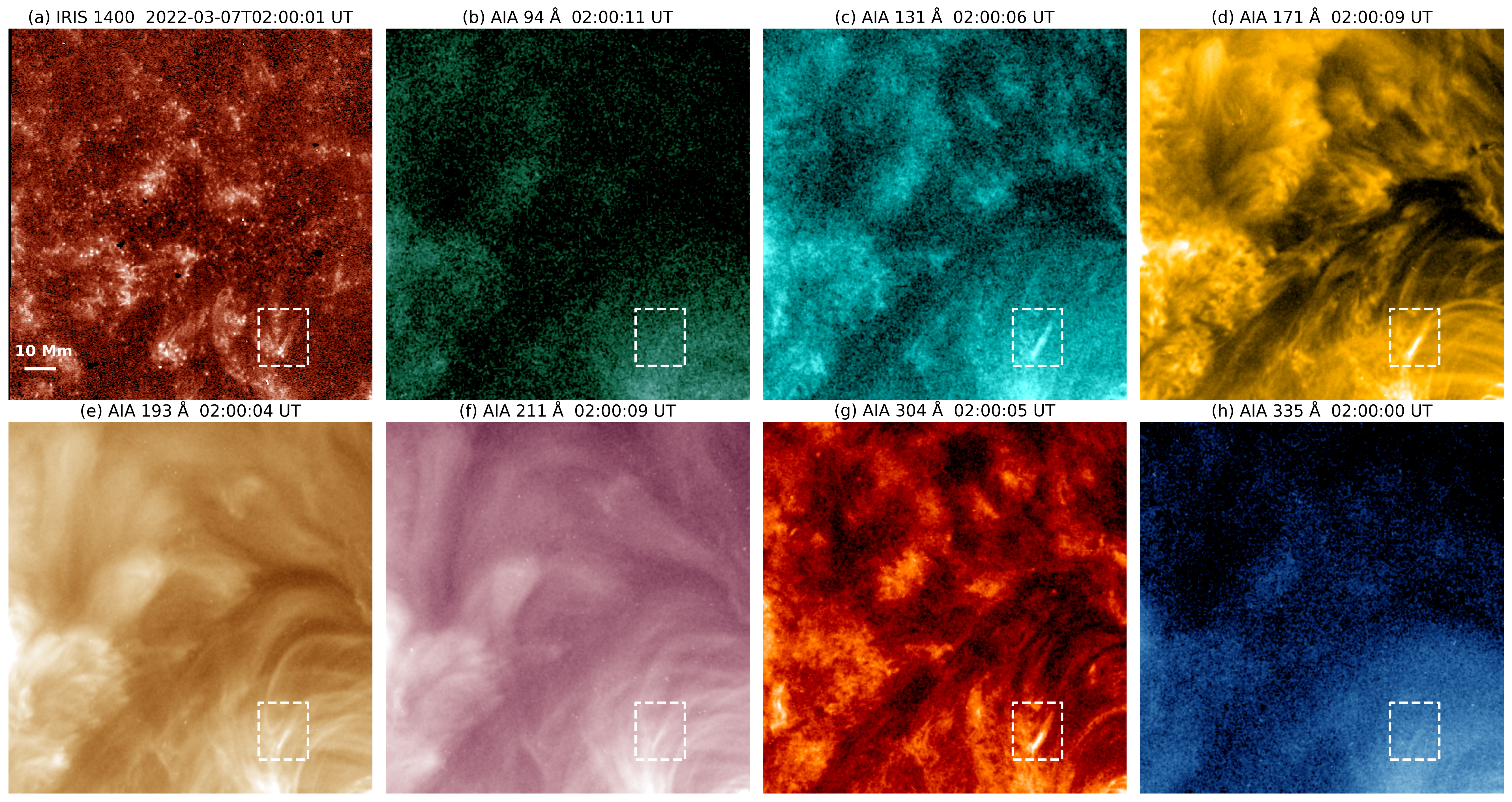}
    \end{overpic}
        \caption{Near-simultaneous snapshots of S1 in the IRIS SJI~1400~\AA\ passband (a) and in different AIA EUV passbands (b--h), covering the same field of view. The white dashed rectangle marks the same ROI as in Fig.~\ref{Fig1}. The absence of detectable S1 emission in the AIA~94~\AA\ and AIA~335~\AA\ passbands, shown in panels~(b) and~(h) respectively, indicates that the S1 plasma does not reach temperatures near the peak response of these passbands ($\sim$7~MK and $\sim$2.5~MK, respectively).}
    \label{FigA1_a}
\end{figure*}

\section{Width of the loop}
\label{app:width}
We fit each cross sectional intensity profile shown in Fig.~\ref{Fig3} with a single Gaussian function, following the methodology of \citet{Vasanth2025}, and measured the full width at half maximum (FWHM) at every epoch, to test whether the loop width changes during the apparent unwinding of the strands.
\begin{figure*}[htbp]
\centering
\includegraphics[width=0.99\textwidth]{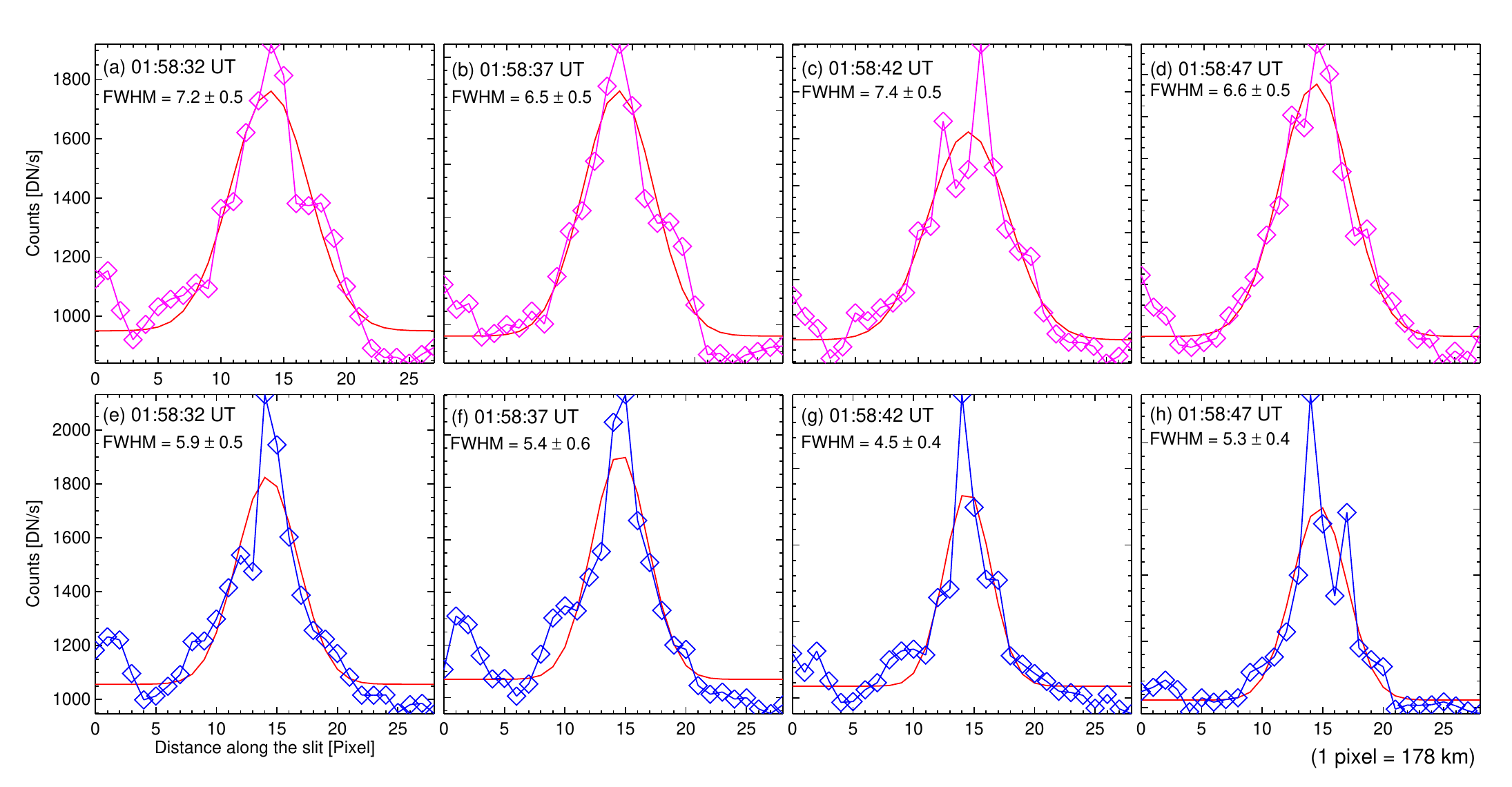}
\caption{Single Gaussian fits (red) to the cross sectional intensity profiles extracted along the two slits of Fig.~\ref{Fig3}, at the four epochs shown in Fig.~\ref{Fig3}. The fitted FWHM, in pixels, is annotated in each panel. The FWHM fluctuates by about 1 pixel from frame to frame regardless of profile shape, but a resolved double peak appears only during 01:58:42~UT to 01:58:47~UT (onset of magnetic reconnection), with a peak to peak separation of 3 to 4 pixels.}
\label{Fig3_A}
\end{figure*}

\section{Space-time plots}
\label{app2}
We generate Space-Time plots along the loop axis to characterize brightenings and to verify if there are any collimated outflows associated with it.
\begin{figure*}[htbp]
    \centering
    \begin{subfigure}{0.49\textwidth}
        \centering
        \begin{overpic}[width=\textwidth]{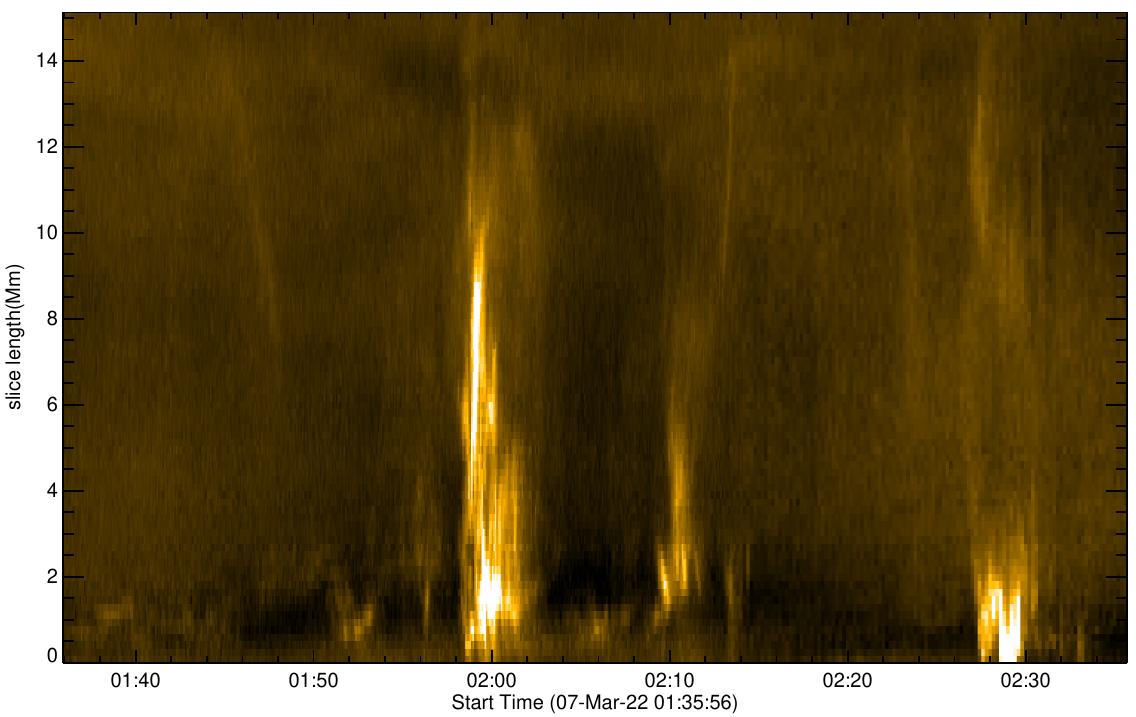}
        \end{overpic}
    \end{subfigure}
    \hspace{0.01cm}
    \begin{subfigure}{0.49\textwidth}
        \centering
        \begin{overpic}[width=\textwidth]{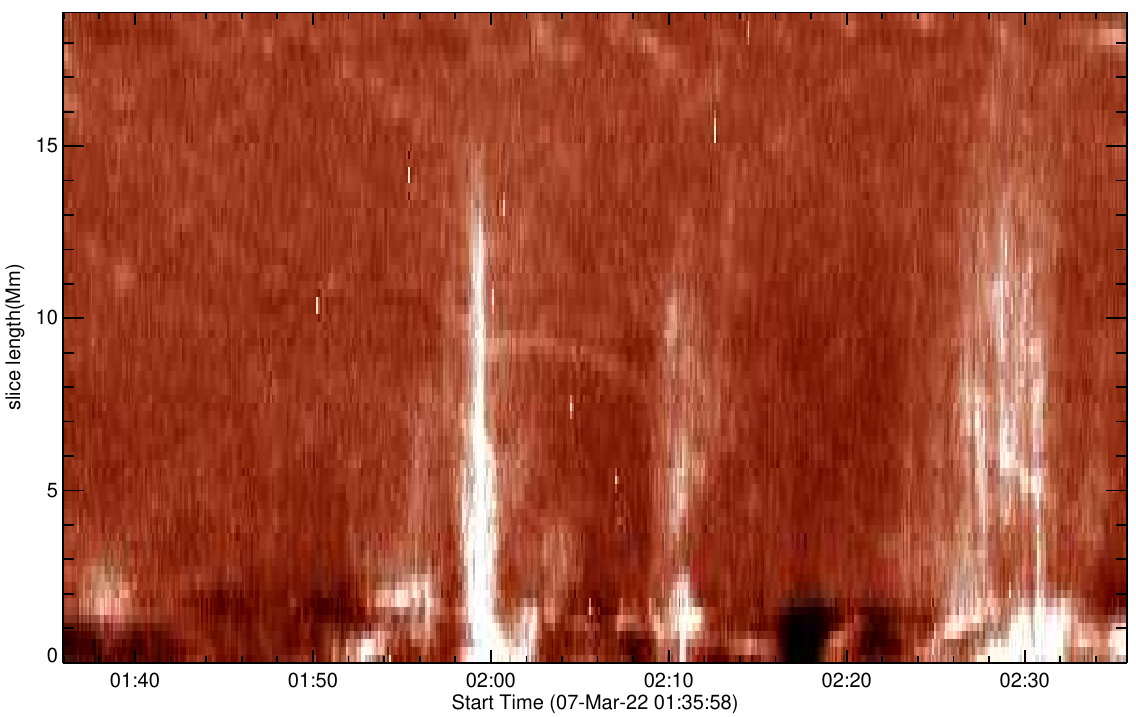}
        \end{overpic}
    \end{subfigure} \\
    \begin{subfigure}{0.49\textwidth}
        \centering
        \begin{overpic}[width=\textwidth]{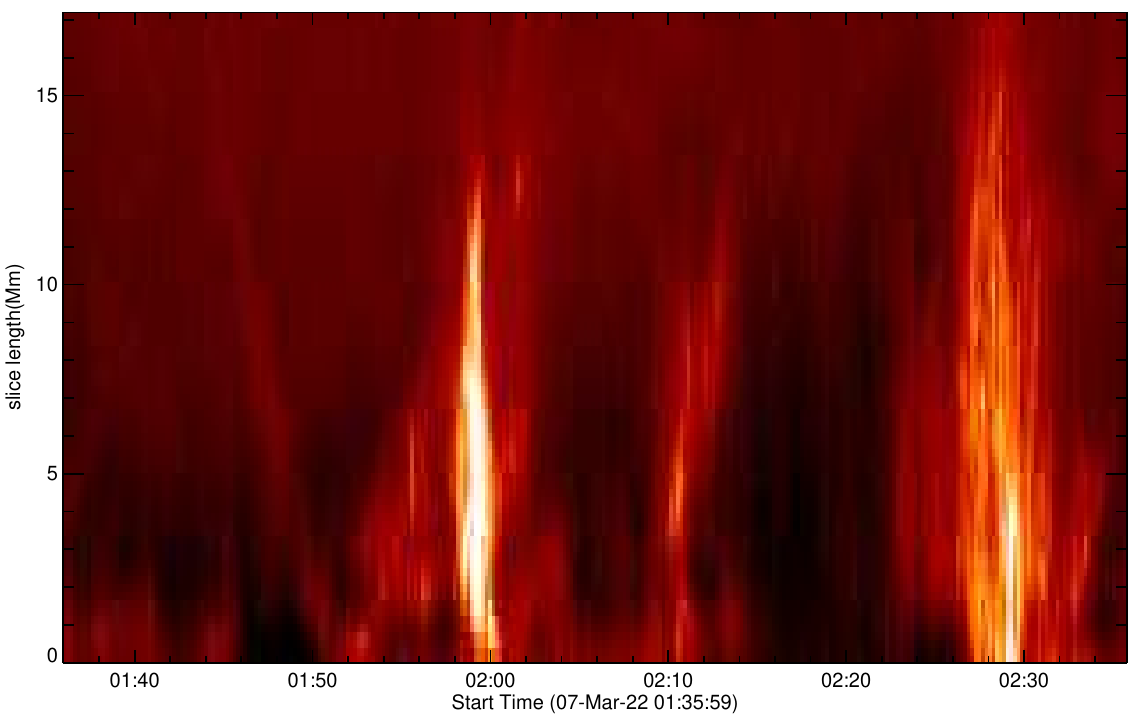}
            \put(90,55){\color{white} (c)}
            \put(90,119){\color{white} (a)}
        \end{overpic}
    \end{subfigure}
    \hspace{0.01cm}
    \begin{subfigure}{0.49\textwidth}
        \centering
        \begin{overpic}[width=\textwidth]{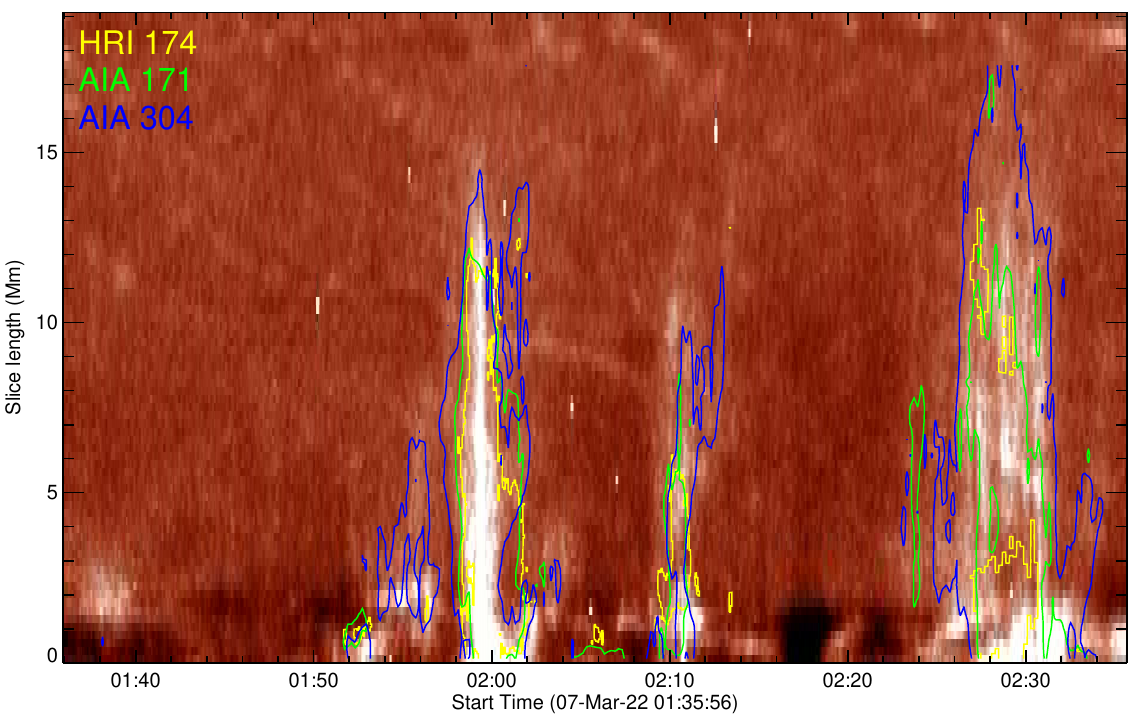}
            \put(90,55){\color{white} (d)}
            \put(90,119){\color{white} (b)}
        \end{overpic}
    \end{subfigure}
    \caption{Space--time (X--T) plots constructed along the loop axis for the (a) HRI$_{\rm{EUV}}$, (b) IRIS SJI 1400~\AA, and (c) AIA 304~\AA\ passbands. (d) X--T map of IRIS SJI 1400~\AA\ overlaid with intensity contours from the HRI$_{\rm{EUV}}$, AIA 171~\AA, and AIA 304~\AA\ X--T maps. The X--T maps in panels (a)--(d) are consistent with loop-aligned brightening rather than collimated plasma outflow.}
    \label{FigA2}
\end{figure*}

\section{Intensity uncertainties}
\label{app3}

The intensity uncertainty at each pixel is estimated as $\sigma = \sqrt{\sigma_{\rm phot}^{2} + \sigma_{\rm read}^{2}}$, where $\sigma_{\rm phot}$ is the photon noise and $\sigma_{\rm read}$ is the detector readout noise, both expressed in DN. For HRI$_{\rm EUV}$, with a gain of $g_{\rm HRI} = 6.85$~DN~photon$^{-1}$, a readout noise of 2~DN \citep{Gorman2023}, and an exposure time of $t = 2.8$~s, the uncertainty is $\sigma_{\rm HRI} = \sqrt{g_{\rm HRI} I t + 4}$~DN, where $I$ is the observed intensity in DN~s$^{-1}$. For IRIS SJI 1400~\AA, with a gain of $g_{\rm IRIS} = 12$~photons~DN$^{-1}$, a readout noise of 3.1~DN \citep{DePontieu2014}, and an exposure time of $t = 2.0$~s, the uncertainty is $\sigma_{\rm IRIS} = \sqrt{I t/g_{\rm IRIS} + 9.61}$~DN.

\section{Light curves}
\label{app4}
We studied the light curves using the coaligned observations of IRIS and HRI$_{\rm EUV}$. The light curves are generated from sub-regions of 3$\times$3 pixels, placed over different sub-structures within the loop system, to examine whether these sub-structures behave differently, both spatially and across different layers of the solar atmosphere.

\begin{figure*}[htbp]
    \centering
    \begin{subfigure}{0.46\textwidth}
        \centering
        \begin{overpic}[width=\textwidth]{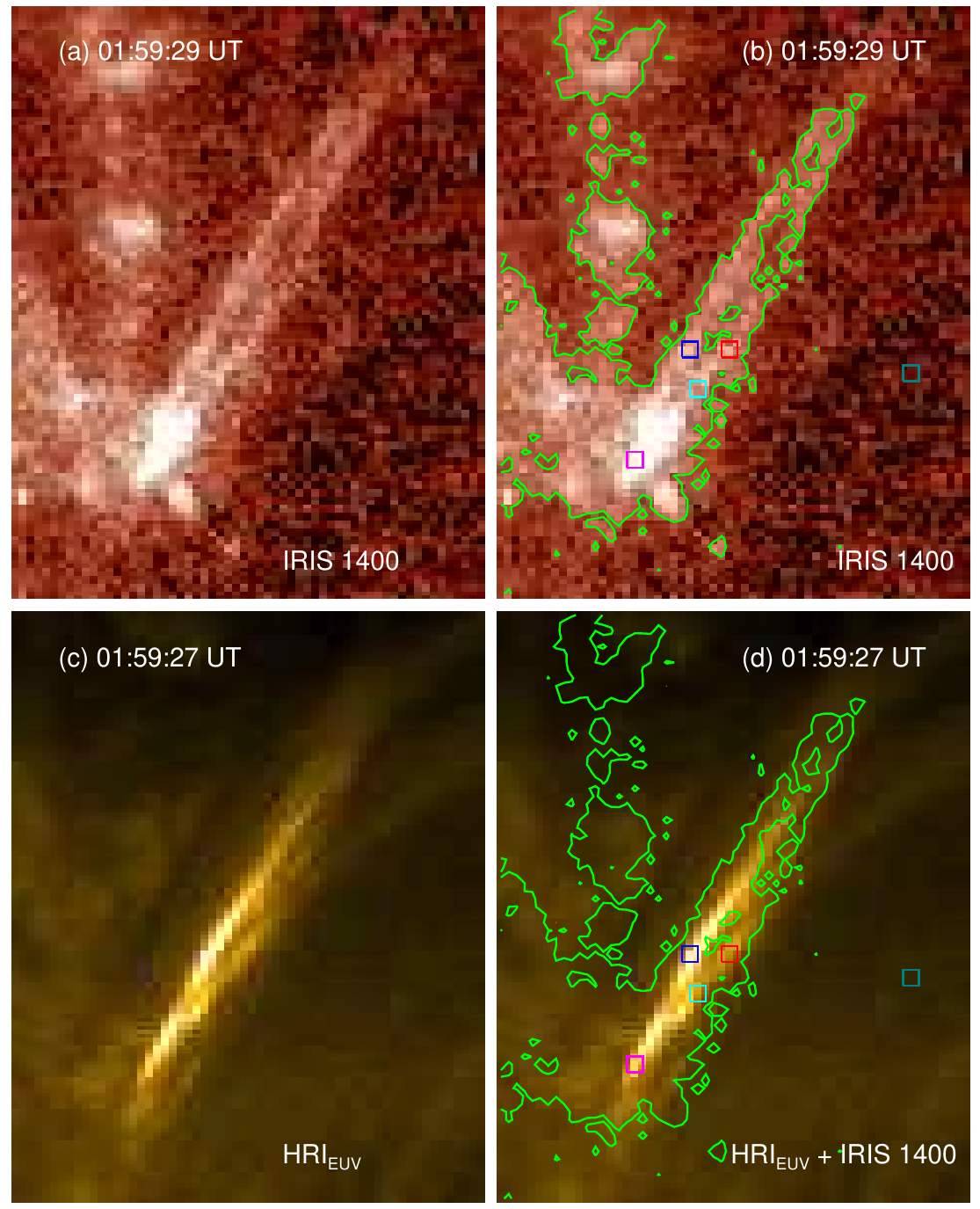}
        \end{overpic}
    \end{subfigure}
    \begin{subfigure}{0.53\textwidth}
        \centering
        \raisebox{0.37cm}{%
        \begin{overpic}[width=\textwidth]{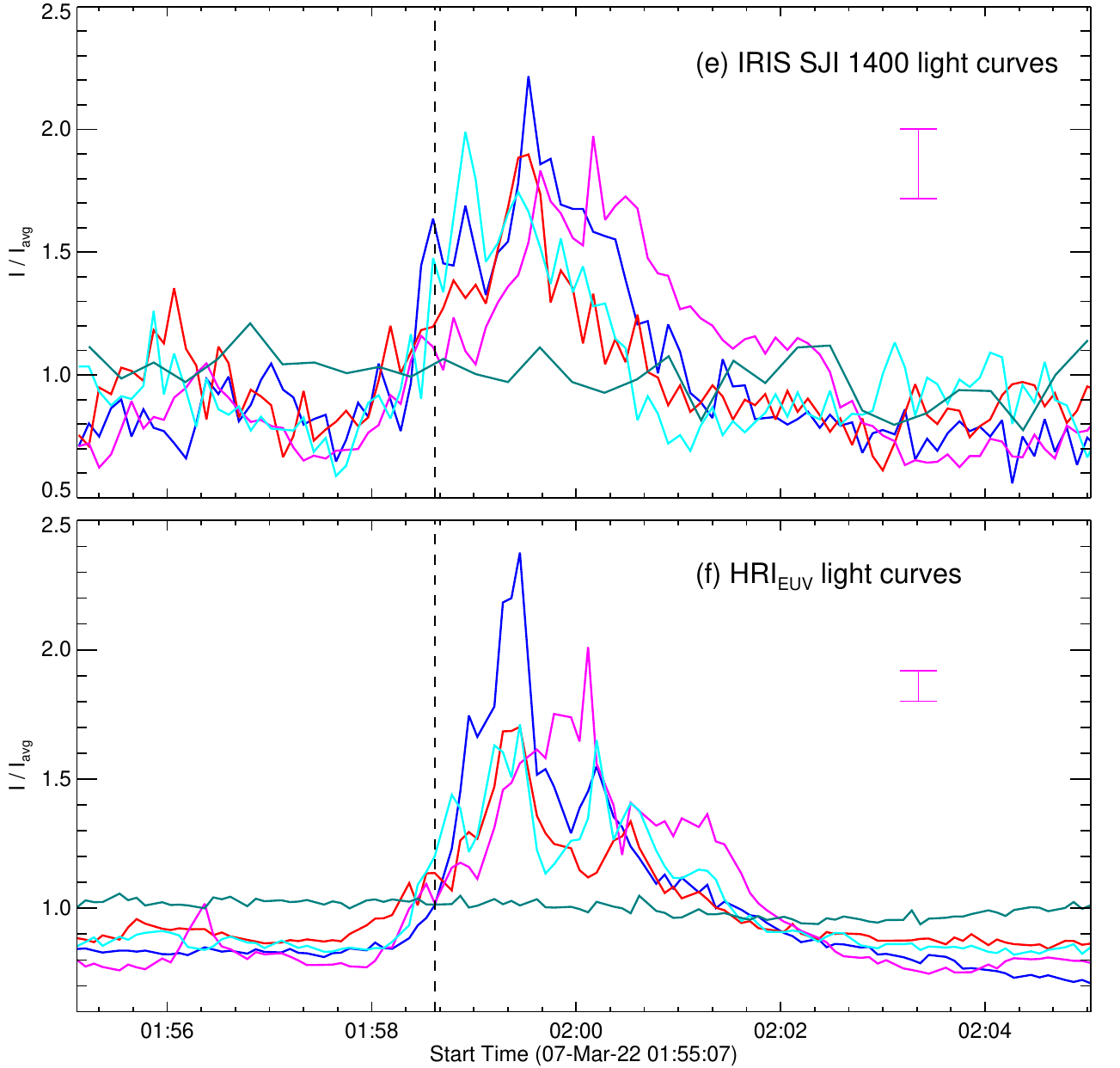}
        \end{overpic}
        }
    \end{subfigure}
    \caption{(a)--(d) IRIS SJI 1400~\AA\ and HRI$_{\rm{EUV}}$ snapshots of S1 near its peak brightening. (e) and (f) Normalized intensity light curves of different subregions of S1 extracted from the IRIS SJI 1400~\AA\ and HRI$_{\rm{EUV}}$ passbands, respectively. The teal solid curve represents the background intensity variation corresponding to the background subregion marked by the teal square. The vertical dashed line at 01:58:42~UT indicates the onset of magnetic reconnection, as inferred from the observed unwinding motion and the subsequent brightening of S1.}
    \label{FigA3}
\end{figure*}

\section{Localized brightenings and relaxation of strands}
\label{app5}

\begin{figure*}[htbp]
    \centering
    \begin{overpic}[width=0.99\textwidth]{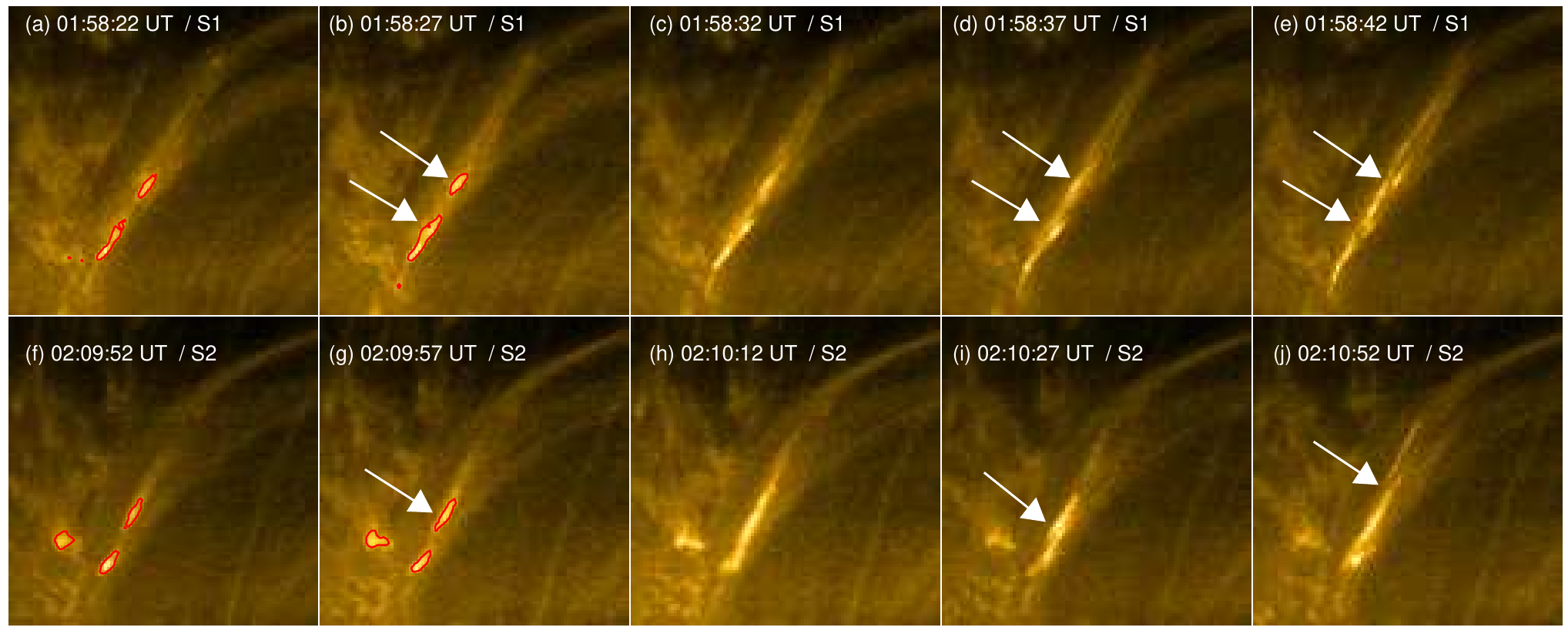}
    \end{overpic}
   \caption{Successive HRI$_{\rm EUV}$ snapshots illustrating localized brightenings 
on the coronal loop and the subsequent relaxation of braided strands during S1 (a--e) and S2 (f--j). Red contours drawn at a high-intensity threshold to delineate the localized brightening regions in (a)--(b) and (f)--(g). Arrows in (b) and (g) indicate the same brightening regions, where relaxation of the strands is subsequently visible in (d)--(e) and (i)--(j).}
    \label{FigA5}
\end{figure*}

Figure~\ref{FigA5}(a)--(e) and (f)--(j) show successive HRI$_{\rm EUV}$ 
snapshots during S1 and S2, respectively. The red contours and arrows highlight 
the regions of localized brightening, which spatially coincide with the locations 
where relaxation of the braided strands is subsequently observed, supporting the interpretation of reconnection-driven relaxation discussed in Sect.~\ref{res2}.

\section{Evolution of magnetic flux and horizontal velocity}
\label{app6}

\begin{figure}[htbp]
    \centering
    \begin{overpic}[width=\columnwidth]{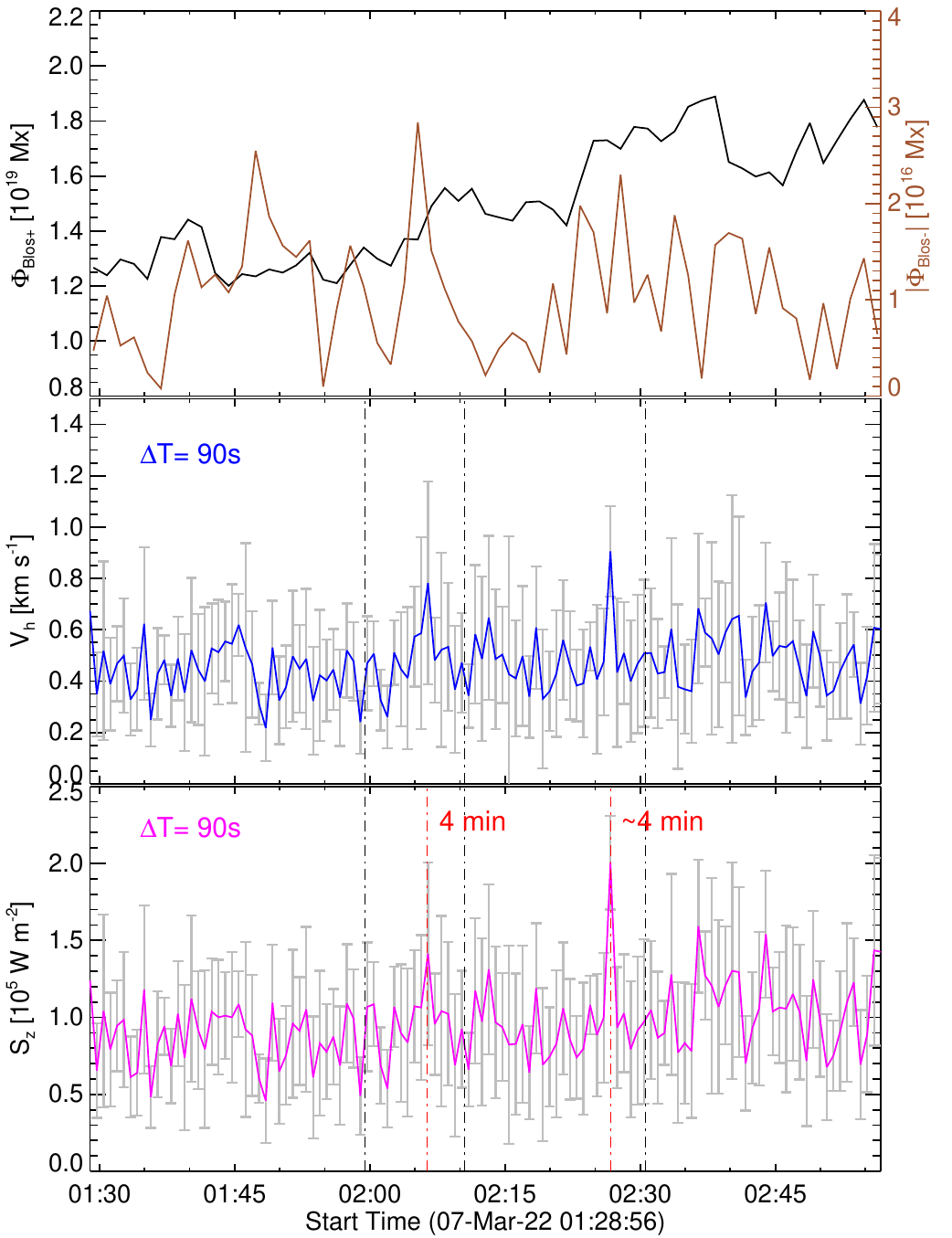}
        \put(65,94){(a)}
        \put(65,64){(b)}
        \put(65,33){(c)}
    \end{overpic}
    \caption{(a) Temporal evolution of the total unsigned magnetic flux in regions of positive (black) and negative (brown) polarity, computed over the FOV marked by the white dashed rectangle in Fig.~\ref{Fig4}. (b) and (c) Same as Figs.~\ref{Fig7}(c) and~\ref{Fig7}(e), respectively, but derived from the DAVE analysis using a reduced cadence of $\Delta t = 90$~s between successive $B_{\rm{LOS}}$ magnetograms.}
    \label{FigA4}
\end{figure}

The total unsigned magnetic flux, defined as $\Phi = \sum |B_{\rm{LOS}}|\, dA$, where $dA$ is the area of a single pixel in cm$^2$, is computed separately for regions of positive and negative polarity within the footpoint region enclosed by the white dashed rectangle in Fig.~\ref{Fig4}. The temporal evolution of $\Phi$ over the interval 01:28--03:00~UT on 2012 March 7 is presented in Fig.~\ref{FigA4}(a), and shows no significant variation throughout this period. The near-constant flux indicates the absence of detectable flux emergence or cancellation at the spatial resolution limit of HMI during this interval.

To further validate the robustness of the energy injection signatures identified using the DAVE analysis at $\Delta t = 45$~s (Section~\ref{res4}), we repeated the analysis using a degraded cadence of $\Delta t = 90$~s over the same FOV defined by the white dashed rectangle. The resulting temporal evolution of the mean horizontal velocity $V_{\rm{h}}$ and the proxy Poynting flux $S_z$ are shown in Figs.~\ref{FigA4}(b) and~\ref{FigA4}(c), respectively. The major energy-injection episodes persist at the degraded cadence of $\Delta t = 90$~s, confirming that these signatures are not artifacts of noise. However, the absence of distinct peaks in $V_{\rm{h}}$ and $S_z$ prior to the first brightening at $\Delta t = 90$~s indicates the short-lived nature of the corresponding energy injection episode, with a duration likely shorter than 2~minutes.

\end{appendix}

\end{document}